\documentclass[aps,prd,twocolumn,prd,showpacs,showkeys,preprintnumbers,bibnotes,floatfix,longbibliography,notitlepage,nofootinbib,superscriptaddress,superscriptgaddress,
]{revtex4-2}

\pdfoutput=1
\usepackage{amsmath}
\usepackage{amsfonts}
\usepackage{amssymb}
\usepackage{mathrsfs}
\usepackage{graphicx}
\usepackage{color}
\usepackage{bbding}
\usepackage{tabularx}
\usepackage[usenames,dvipsnames,table]{xcolor}
\usepackage[normalem]{ulem}
\usepackage{makecell}
\usepackage{slashed}
\usepackage{braket}
\usepackage{booktabs}

\usepackage[hidelinks]{hyperref}

\hypersetup{colorlinks,citecolor= blue,linkcolor= blue, urlcolor=blue}

\usepackage{multirow}
\usepackage{makecell}
\usepackage{upgreek}
\usepackage[capitalise]{cleveref}

\usepackage{xcolor}

\begin{document}

\title{Toward Closing the Turner Window and the Cosmological Triangle with Reactor Axions}

\author{Haotian Li}
\email{602025220024@smail.nju.edu.cn}
\affiliation{Department of Physics, Nanjing University, Nanjing 210093, China}

\author{Zuowei Liu}
\email{zuoweiliu@nju.edu.cn}
% \thanks{Corresponding author.\\ zuoweiliu@nju.edu.cn}
\affiliation{Department of Physics, Nanjing University, Nanjing 210093, China}

\author{Ningqiang Song}
\email{songnq@itp.ac.cn}
% \thanks{Corresponding author.\\ songnq@itp.ac.cn}
\affiliation{Institute of Theoretical Physics, Chinese Academy of Sciences, Beijing, 100190, China}

\date{\today}

\begin{abstract}
Nuclear reactors provide intense, controlled sources of MeV-scale axions that
freely escape the core even at large couplings. We present a comprehensive study of reactor axions produced and
detected solely through hadronic axion-nucleon interactions, overcoming the
trapping barrier that limits astrophysical probes. Using
nuclear shell-model calculations, we evaluate previously unexplored
$^{11}\mathrm{B}^*$ deexcitation axion lines. Employing Bugey-5 heavy-water data via
axion dissociation with these lines closes the entire remaining Turner window above SNO for
pure proton coupling. Mapped onto the axion-photon plane, this bound yields a cosmology-independent exclusion of the
cosmological triangle for KSVZ and nearly all DFSZ benchmarks. We also derive the first consistent nonrelativistic cross section for inverse
Compton-like scattering $a+A\to A+\gamma$. Applied to NEON and TEXONO data with full simulations,
it sets the leading laboratory limits for $m_a\gtrsim 30$~keV, excluding
$|C_{aN}|\gtrsim 0.07$--$0.1$~GeV$^{-1}$ up to $m_a\lesssim 4.45$~MeV for isoscalar coupling, while
resonant absorption on $^7\mathrm{Li}$ and $^{11}\mathrm{B}$ in SoLid can push
sensitivity down to $\mathcal{O} (10^{-4})$~GeV$^{-1}$.

\end{abstract}

\maketitle

\textit{\textbf{Introduction---}} 
The QCD axion, originally proposed via the Peccei--Quinn mechanism, remains the
most compelling solution to the strong CP
problem~\cite{PecceiQuinn1977PRL,PecceiQuinn1977PRD,Weinberg1978,Wilczek1978}.
Both the QCD axion and its broader generalization, axion-like particles (ALPs),
are also well-motivated dark matter candidates when produced through the
misalignment
mechanism~\cite{Preskill1983,AbbottSikivie1983,DineFischler1983,Duffy2009,Arias2012}.
Extensive experimental programs have searched for these particles using
haloscopes~\cite{ADMX2010,ADMX2018,ADMX2021}, beam dumps and
colliders~\cite{BelleII2020,Knapen2017,Li:2025yzb}, and astrophysical and cosmological
observations~\cite{FermiLAT2016,Foster2022,Song:2024rru,CadamuroRedondo2012}.

Complementing these efforts, nuclear reactors can copiously emit axions
through fission-fragment magnetic deexcitations and neutron
capture~\cite{TEXONO:2006spf}. Existing reactor searches, however,
overwhelmingly rely on axion-photon or axion-electron couplings for
detection~\cite{Cavaignac:1982ek,TEXONO:2006spf,AristizabalSierra:2020rom,NEON:2024kwv},
leaving the purely hadronic scenario governed solely by axion-nucleon
interactions largely unexplored. At low energies, this interaction is
described by the derivative coupling
\begin{equation}\label{eq:aNN-lagrangian}
    \mathcal{L}_{aNN}=
    \partial_\mu a \left(
    C_{ap}\,\bar{p}\gamma^\mu\gamma^5 p
    + C_{an}\,\bar{n}\gamma^\mu\gamma^5 n
    \right),
\end{equation}
which directly probes the defining hadronic sector of the QCD axion without
relying on its electromagnetic or leptonic couplings.

Hadronically coupled axions face stringent bounds from supernova cooling, yet
Turner showed that sufficiently strongly coupled axions become trapped inside
the proto-neutron star, leaving an allowed region for
$C_{aN}\gtrsim 10^{-7}$~GeV$^{-1}$ known as the Turner
window~\cite{Turner1988,Haxton:2026pty}. Although searches for solar and
supernova axions exclude portions of this
space~\cite{Bhusal2021,Carenza2019,Lella2024} and laboratory searches for
spin-dependent fifth forces constrain large couplings at low
masses~\cite{Cong:2024qly,Bednyakov:2004xq,Ramsey:1979bzw,Vasilakis:2008yn,Ledbetter:2012xd},
astrophysical bounds lose sensitivity at large couplings due to axion trapping
and reabsorption. Consequently, the
Turner window remains open for $m_a\gtrsim 10^{-2}$~eV and
$C_{aN}\gtrsim 10^{-3}$~GeV$^{-1}$. Terrestrial reactors overcome this trapping
barrier because axions freely escape the reactor core across this 
coupling range.

In this \textit{Letter}, we perform a comprehensive study of reactor axions relying solely
on the hadronic interaction in Eq.~\eqref{eq:aNN-lagrangian} for both
production and detection. We demonstrate that nuclear deexcitation and neutron capture on proton
dominate the reactor axion flux by orders of magnitude. In particular, we
compute the previously uninvestigated $^{11}\mathrm{B}^*$ deexcitation axions using dedicated nuclear shell-model calculations. Because
these MeV-scale axions lie above the deuteron breakup threshold,
they enable detection via axion-induced deuteron dissociation in the Bugey-5 heavy-water reactor neutrino
experiment~\cite{Riley1999Bugey}. We find that Bugey-5 closes the entire
remaining Turner window above the SNO bound for pure proton coupling up to $m_a\lesssim 8.9$~MeV, ruling out
the benchmark QCD axion band across this mass range.

Axion-induced deuteron dissociation is largely suppressed in the isoscalar limit
$C_{ap}=C_{an}$. To probe this
parameter space and provide independent cross-checks, we present the first
consistent nonrelativistic derivation of the inverse Compton-like scattering
cross section, $a+A\to A+\gamma$, including both pole terms and the contact term, and apply it with full detector simulations
to published NEON~\cite{NEON:2024kwv} and TEXONO~\cite{TEXONO:2009knm} spectra. NEON and TEXONO set the
leading laboratory bounds for $m_a\gtrsim 30$~keV, excluding
$C_{aN}\gtrsim 0.07$--$0.1$~GeV$^{-1}$ up to $m_a\lesssim 4.45$~MeV. We further
show that resonant axion absorption on $^7\mathrm{Li}$ and $^{11}\mathrm{B}$ in
detectors can improve these
sensitivities by orders of magnitude, independently testing both isovector
and isoscalar couplings.

Finally, we recast our constraints into the axion-photon coupling plane
for benchmark KSVZ-like and DFSZ-like models and confront them with the ``cosmological triangle''---a sub-MeV gap
between beam dump, horizontal branch (HB) stars, and SN~1987A
bounds~\cite{DentEtAl2020,Brdar:2020dpr}.
% that can remain viable in nonstandard
% cosmologies~\cite{MILLEA_KEY,DEPTA_KEY}. 
Our reactor bounds provide a
cosmology-independent laboratory exclusion of the entire cosmological triangle
for the KSVZ model and nearly the full parameter space of the DFSZ model.

\textit{\textbf{Axion Production---}}
We evaluate four axion production channels in a nuclear reactor core: nuclear
deexcitation, thermal neutron capture, Compton-like scattering, and
nucleon bremsstrahlung.

\textit{Neutron capture and nuclear deexcitaion.} Excited nuclei in a reactor core can deexcite by emitting photons or axions. 
As a pseudoscalar particle, the selection rules ensure that axion can only be generated through a magnetic transition. 
We
include the dominant fission-product transitions---$^{91}\mathrm{Y}^*$,
$^{97}\mathrm{Nb}^*$, $^{135}\mathrm{Xe}^*$, and $^{137}\mathrm{Ba}^*$
($526$--$743$~keV)---as well as thermal neutron capture on protons,
$n+p\to d+a$ ($2.23$~MeV), and on $^{10}\mathrm{B}$, which yields the
$478$~keV $^7\mathrm{Li}^*$ line via
$^{10}\mathrm{B}(n,\alpha)^7\mathrm{Li}^*$. Beyond channels previously studied
in reactor axion searches, we also include four $^{11}\mathrm{B}^*$
deexcitation lines from $^{10}\mathrm{B}(n,\gamma)^{11}\mathrm{B}^*$ spanning
$2.30$--$8.92$~MeV. Because the nuclear structure parameters for these
transitions are often estimated~\cite{TEXONO:2006spf} or unavailable, we
perform dedicated shell-model calculations with
\texttt{BIGSTICK}~\cite{anuc:BIGSTICK} for $^7\mathrm{Li}^*$ and
$^{11}\mathrm{B}^*$. All transition channels, their axion-to-photon branching
ratios $(\Gamma_a/\Gamma_\gamma)_i$, and the adopted nuclear parameters are
detailed in the Supplemental Material~\cite{SM}.

Axions from neutron capture and nuclear deexcitation are nearly monoenergetic,
with differential flux for channel $i$ given by~\cite{Angel:2026sxo}
\begin{equation}\label{eq:axion flux}
    \left(\frac{d\Phi_a}{dE_a}\right)_i
    = R_f Y^i_\gamma \left(\frac{\Gamma_a}{\Gamma_\gamma}\right)_i
      \mathcal{P}_{\mathrm{surv}}\,\delta(E_\gamma - E_a)\,,
\end{equation}
where $R_f = 3.12\times 10^{19}\,(P/\mathrm{GW})\,\mathrm{s}^{-1}$ is the
fission rate for reactor thermal power $P$, and $\mathcal{P}_{\mathrm{surv}}$
is the axion survival probability. For purely hadronic interactions, axions
neither decay nor suffer appreciable absorption before reaching the detector
across the parameter space considered, so we set
$\mathcal{P}_{\mathrm{surv}}=1$ (unless for the
KSVZ/DFSZ recast that we will discuss later). Photon yields per fission
$Y_\gamma^i$ are taken from Ref.~\cite{TEXONO:2006spf}, except for
$^{11}\mathrm{B}^*$, which we estimate below. 

The total cross section for thermal neutron capture on $^{10}\mathrm{B}$ is
$\sigma_{\mathrm{abs}}=3837~\mathrm{b}$~\cite{prosdocimi1963precise}.
The EGAF partial photon-production cross sections $\sigma_{\gamma,i}$ for the $4.4745$,
$4.444$, $2.297$, and $8.9167$ MeV $^{11}\mathrm{B}$ lines are $2.26$, $196$,
$27.1$, and $38.7$ mb, respectively~\cite{anuc:EGAFB11}.
In a reactor, the average number of neutron absorptions on $^{10}\mathrm{B}$
per fission is $Y_{10}=0.28$~\cite{TEXONO:2005fmk}.
The yield for line $i$ is
$Y_\gamma^i = Y_{10}\,\sigma_{\gamma,i}/\sigma_{\mathrm{abs}}$~\cite{Lou:2026peo}.
This gives $1.65\times10^{-7}$,
$1.43\times10^{-5}$, \mbox{$1.98\times10^{-6}$}, and $2.82\times10^{-6}$ photons per fission,
respectively.

\begin{figure}[!t]
    \centering
    \includegraphics[width=\linewidth]{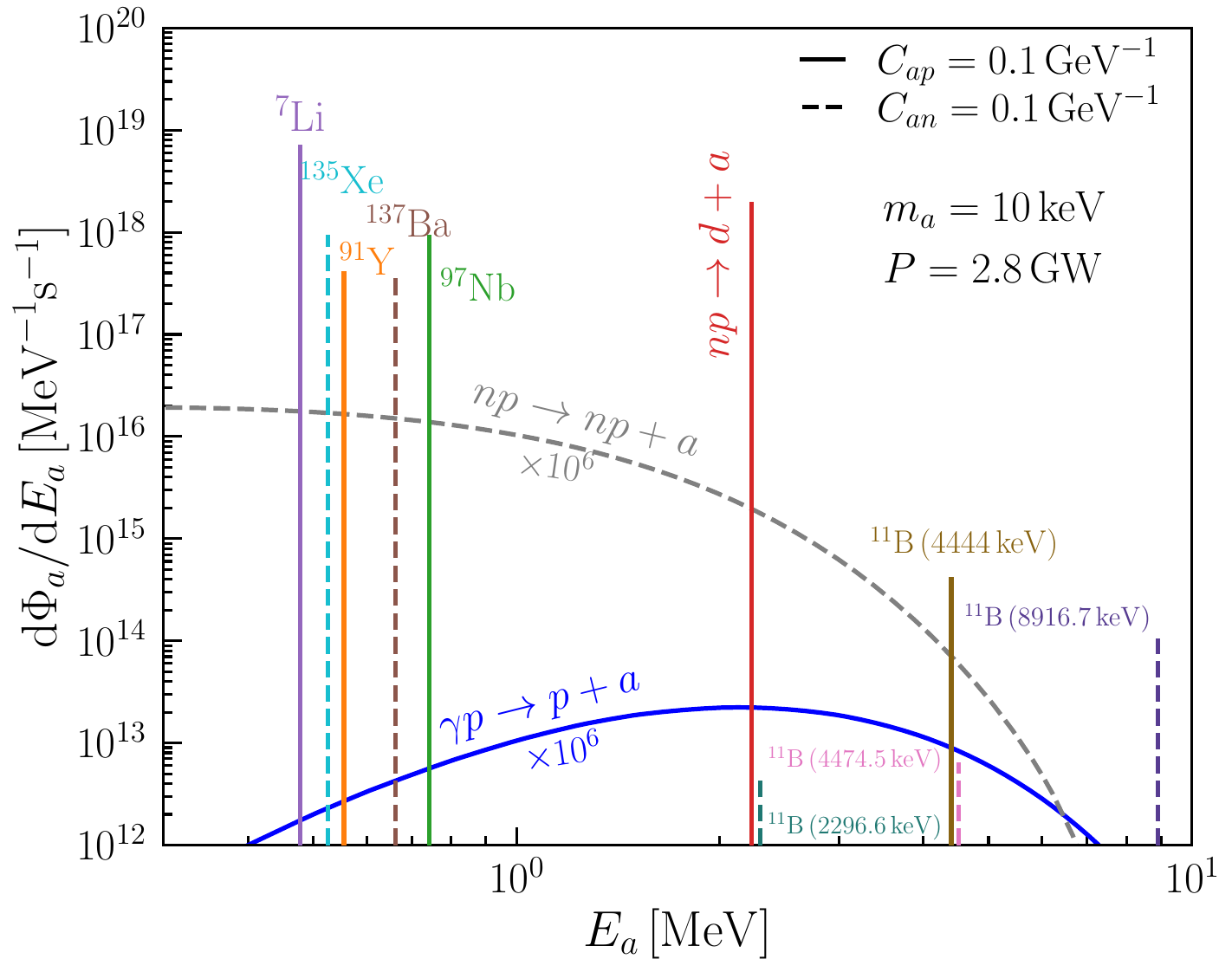}
    \caption{Axion fluxes produced in a reactor core from the processes considered in this work. The solid lines assume $C_{ap}=0.1\ \mathrm{GeV}^{-1}$ and $C_{an}=0$, while the dashed lines assume the opposite. The axion fluxes from the Compton-like process and nucleon bremsstrahlung are rescaled by a factor of $10^6$ to be visible. We take $m_a=10$ keV and the reactor power $P=2.8$ GW.}
    \label{fig:axion_flux}
\end{figure}

\textit{Compton-like process.} A nucleus can also absorb a photon in the reactor core, and emit an axion without transitioning through a resonant excited state. 
Starting with protons, which are
abundant in the water moderator and coolant, the resulting axion flux can be
estimated as
\begin{equation}
\frac{d\Phi_a}{dE_a}\simeq\frac{d\Phi_\gamma}{dE_\gamma}
\frac{2r\,\sigma(\gamma+p\to p+a)}
{\sigma_{\gamma\mathrm{UO}_2}
+r\,\sigma_{\gamma\mathrm{H}_2\mathrm{O}}}\,,
\end{equation}
where $E_\gamma\simeq E_a$ and
$r = n_{\mathrm{H}_2\mathrm{O}}/n_{\mathrm{UO}_2} \simeq 2.0$ is the ratio of
volume-averaged $\mathrm{H}_2\mathrm{O}$ and $\mathrm{UO}_2$ number densities
in a standard PWR benchmark~\cite{OECDNEA:2000Transmutation}. The total photon
cross sections $\sigma_{\gamma\mathrm{UO}_2}$ and
$\sigma_{\gamma\mathrm{H}_2\mathrm{O}}$ are taken from the XCOM
database~\cite{NIST:XCOM}, while $d\Phi_\gamma/dE_\gamma$ is the reactor
photon spectrum parameterized from FRJ-1~\cite{AristizabalSierra:2020rom},
\begin{equation}
\frac{d\Phi_\gamma}{dE_\gamma}=0.58\times10^{21}
\left(\frac{P}{\mathrm{GW}}\right)e^{-1.1E_\gamma/\mathrm{MeV}}\,\mathrm{MeV}^{-1}\mathrm{s}^{-1}\,.
\end{equation}
In the limit $m_a\ll E_\gamma\ll m_p$, the production cross section is
\begin{equation}
\sigma(\gamma+p\to p+a)\simeq\frac{\alpha C_{ap}^{\,2}E_\gamma^2}{3m_p^2}\left(2\mu_p^2+2\right)\,,
\label{eq:gammap}
\end{equation}
where $\mu_p$ is the proton magnetic moment in units of the nuclear magneton.

% Adopting the standard PWR benchmark with $V_{\rm H_2O}/V_{\rm UO_2}=1.929$, $\rho_{\rm H_2O}=0.7136~\rm g\cdot cm^{-3}$, and $\rho_{\rm UO_2}=10.29~\rm g\cdot cm^{-3}$, we obtain $r\simeq2.0$~\cite{OECDNEA:2000Transmutation}. 

\textit{Nucleon bremsstrahlung.}
Fission neutrons also scatter off protons in the water and radiate axions via $np\to np+a$. We evaluate the
cross section in the nonrelativistic nucleon limit, with the soft-axion approximation based on a
partial-wave expansion. Unlike the conventional soft-photon
approximation~\cite{Rrapaj:2015wgs}, where the leading radiation factor factorizes
from the elastic scattering amplitude, the axion-nucleon coupling acts
nontrivially on nucleon spin and induces spin flips. Our calculation retains
the full spin-dependent structure and coherently combines initial- and
final-state radiation; details are presented in our companion
paper~\cite{LiBremsstrahlung}.

As shown in Fig.~\ref{fig:axion_flux}, the integrated fluxes from Compton-like scattering and nucleon bremsstrahlung are many orders of magnitude smaller
than those from neutron capture and nuclear deexcitation. Because axions couple to nuclear spin rather than total nucleon number, including heavier
nuclei yields only moderate enhancement over the proton-only
rates. We therefore neglect both continuum production channels in the remainder of this work.

\textit{\textbf{Axion Detection---}}
%\label{sec:detection}
For axion detection in the detector, we investigate the inverse processes of the axion production channels, including the inverse Compton-like process, resonant axion absorption and axion-induced deuteron dissociation.

\textit{Inverse Compton process.} 
In the regime where the axion energy is far from resonance, an axion can
scatter off a target nucleus $A$ of mass $m_T$, charge $Ze$, and ground-state
spin $J$ via $a+A\to A+\gamma$. Neglecting intermediate excited nuclear
states, the nonrelativistic scattering amplitude in second-order perturbation
theory is
\begin{equation}
\begin{split}
    \mathcal{M}_{\rm NR}=&\sum_{M=-J}^J\left(\frac{\bra{f}H^{\rm NR}_{\gamma}\ket{JM}\bra{JM}H^{\rm NR}_{a}\ket{i}}{E_i-E_{0_s}+i0}\right.\\
    &+\left.\frac{\bra{f}H^{\rm NR}_{a}\ket{JM}\bra{JM}H^{\rm NR}_{\gamma}\ket{i}}{E_i-E_{0_u}+i0}\right)\\
    &+\bra{f}H^{\mathrm{NR}}_{a\gamma N}\ket{i}\,,
\end{split}
\end{equation}
where $\ket{i}$ and $\ket{f}$ denote the initial and final states, and
$\ket{JM}$ labels the intermediate nuclear ground-state multiplet with spin $J$ and magnetic quantum number $M$. The first
two terms correspond to time-ordered axion absorption ($H^{\mathrm{NR}}_{a}$)
and photon emission ($H^{\mathrm{NR}}_{\gamma}$) in the $s$ and $u$ channels,
while the last term represents the four-point contact interaction
$H^{\mathrm{NR}}_{a\gamma N}$. Integrating the differential cross section over
photon emission angles yields the total cross section on target $T$ (see the
Supplemental Material~\cite{SM} for the full derivation),
\begin{equation}
\begin{split}
    \sigma_T
    &= \frac{8\alpha E_a}{9k}\frac{J+1}{J}\Biggl[
       \frac{2k^2}{m_N^2}
       \frac{\mathcal{A}_m^2 \mathcal{A}_a^2}{J^2}
       + \frac{Z^2 k^4}{m_T^2 E_a^2}\mathcal{A}_a^2 \\
    &\quad + \frac{3E_a^2}{m_N^2}\mathcal{A}_c^2
           - \frac{2Z k^2}{m_N m_T}
             \mathcal{A}_a \mathcal{A}_c \Biggr]\,,
\end{split}
\label{eq:xstot}
\end{equation}
where $k = \sqrt{E_a^2-m_a^2}$ is the axion momentum, $m_N$ is the nucleon
mass, and $\mathcal{A}_a = C_{ap}\langle S_p\rangle + C_{an}\langle S_n\rangle$,
$\mathcal{A}_m = \mu_T/2$, and $\mathcal{A}_c = C_{ap}\langle S_p\rangle$
depend on the target proton and neutron spin expectation values
$\langle S_{p,n}\rangle$ and nuclear magnetic moment $\mu_T$ (listed in the
Supplemental Material~\cite{SM}). 
To our knowledge, this is the first consistent 
derivation of the cross section for inverse Compton-like 
scattering $a+T\to T+\gamma$ in the nonrelativistic limit. 
Note that
the formalism also reproduces the cross section 
for the Compton-like process in Eq.~\eqref{eq:gammap}. 
Summing over all target species, the total photon
production rate from the $i$-th transition in a detector at baseline $L_{\rm det}$ is
\begin{equation}
R_i = \sum_T N_T \int dE_a\,\frac{1}{4\pi L_{\rm det}^2}
      \left(\frac{d\Phi_a}{dE_a}\right)_i \sigma_T\,,
\label{eq:detectionrate}
\end{equation}
where $N_T$ is the number of target nuclei $T$.

\textit{Resonant axion absorption.} 
When an axion is emitted via nuclear
deexcitation to the ground state, it can be resonantly absorbed by the same
isotope in the detector, which subsequently deexcites and emits a photon of
the same energy. For instance, $^7\mathrm{Li}$ provides a resonant target for
the $478$~keV axions from $^7\mathrm{Li}^*$ deexcitation. Although nuclear
recoil during emission shifts the axion energy slightly below the resonance
energy, the Doppler motion of the recoiling $^7\mathrm{Li}^*$ nucleus from
$^{10}\mathrm{B}(n,\alpha){}^7\mathrm{Li}^*$ broadens the emission line,
which has a measured full-width at half-maximum (FWHM) of
$12.6$~keV~\cite{ben2016using}. Accounting for the finite axion mass, this
Doppler broadening replaces the delta function in Eq.~\eqref{eq:axion flux}
with the Gaussian profile
\begin{equation}
    \delta(E_a-E_\gamma) \to \frac{1}{\sqrt{2\pi}\,w_{\mathrm{prod}}}
    \exp\left[-\frac{(E_a-E_\gamma)^2}{2w^2_{\mathrm{prod}}}\right]\,,
\end{equation}
where $w_{\mathrm{prod}} = 5.35~\mathrm{keV}\,\sqrt{1-m_a^2/E_a^2}$. On a
$^7\mathrm{Li}$ target, the resonant absorption cross section is~\cite{Krcmar:2001si}
\begin{equation}
    \sigma_{a+{}^7\mathrm{Li}\to {}^7\mathrm{Li}^*}
    = \sigma_0 \frac{\Gamma_a}{\Gamma_\gamma}
      \frac{\sqrt{\pi}\,\Gamma}{\sqrt{2}\,w_{\mathrm{abs}}}
      \exp\left[-\frac{(E_a-E_\gamma)^2}{2w^2_{\mathrm{abs}}}\right]\,,
\end{equation}
where $\sigma_0 = 5.4\times 10^{-21}~\mathrm{cm}^2$, the total width is
$\Gamma \simeq \Gamma_\gamma = 6.3\times 10^{-6}~\mathrm{keV}$, and
$w_{\mathrm{abs}} \sim 1~\mathrm{eV}$ is the room-temperature thermal
absorption width. Similarly, for the $4.444$~MeV $^{11}\mathrm{B}^*$
transition, we calculate the broadened FWHM to be
$6.07$~keV from recoil kinematics~\cite{Hau2011Li7Lifetime}, and a room-temperature absorption width
of $7.1$~eV~\cite{Krcmar:2001si}.

\textit{Axion-induced deuteron dissociation.} 
While deuteron recoil shifts the
axion line from thermal $np$ capture below the breakup threshold of
approximately $2.226~\mathrm{MeV}$, the $^{11}\mathrm{B}^*$ deexcitation
axions lie above this threshold and can dissociate deuterons via
$a+d\to n+p$, with subsequent capture of the outgoing neutron providing the
experimental tag. The spatial one-body axial current couples the spin-triplet
deuteron to the spin-singlet $np$ continuum~\cite{Bhusal2021}. Retaining the
$^1S_0$ and $^1D_2$ final states gives
\begin{equation}
    \sigma_{ad}
    = |\Delta C|^2\,\frac{2\mu k}{3p_{\mathrm{rel}}}
      \left(|I_S|^2 + |I_{D0}|^2 + 2|I_{D1}|^2\right)\,,
\end{equation}
where $\Delta C \equiv C_{ap}-C_{an}$, $\mu$ is the $np$ reduced mass, and
$p_{\mathrm{rel}}$ is the relative momentum of the outgoing $n$ and $p$ in
their center-of-mass frame. We evaluate the radial overlaps $I_S$, $I_{D0}$,
and $I_{D1}$ using bound and continuum wavefunctions obtained with the
Argonne $v_{18}$ interaction~\cite{Wiringa1995AV18} (see Supplemental
Material~\cite{SM} for details of the derivation). The detection rates for resonant absorption and
deuteron dissociation likewise follow from Eq.~\eqref{eq:detectionrate} upon
substituting the respective cross sections and target numbers.

\begin{figure*}[!htb]
    \centering
    \includegraphics[width=0.49\textwidth]{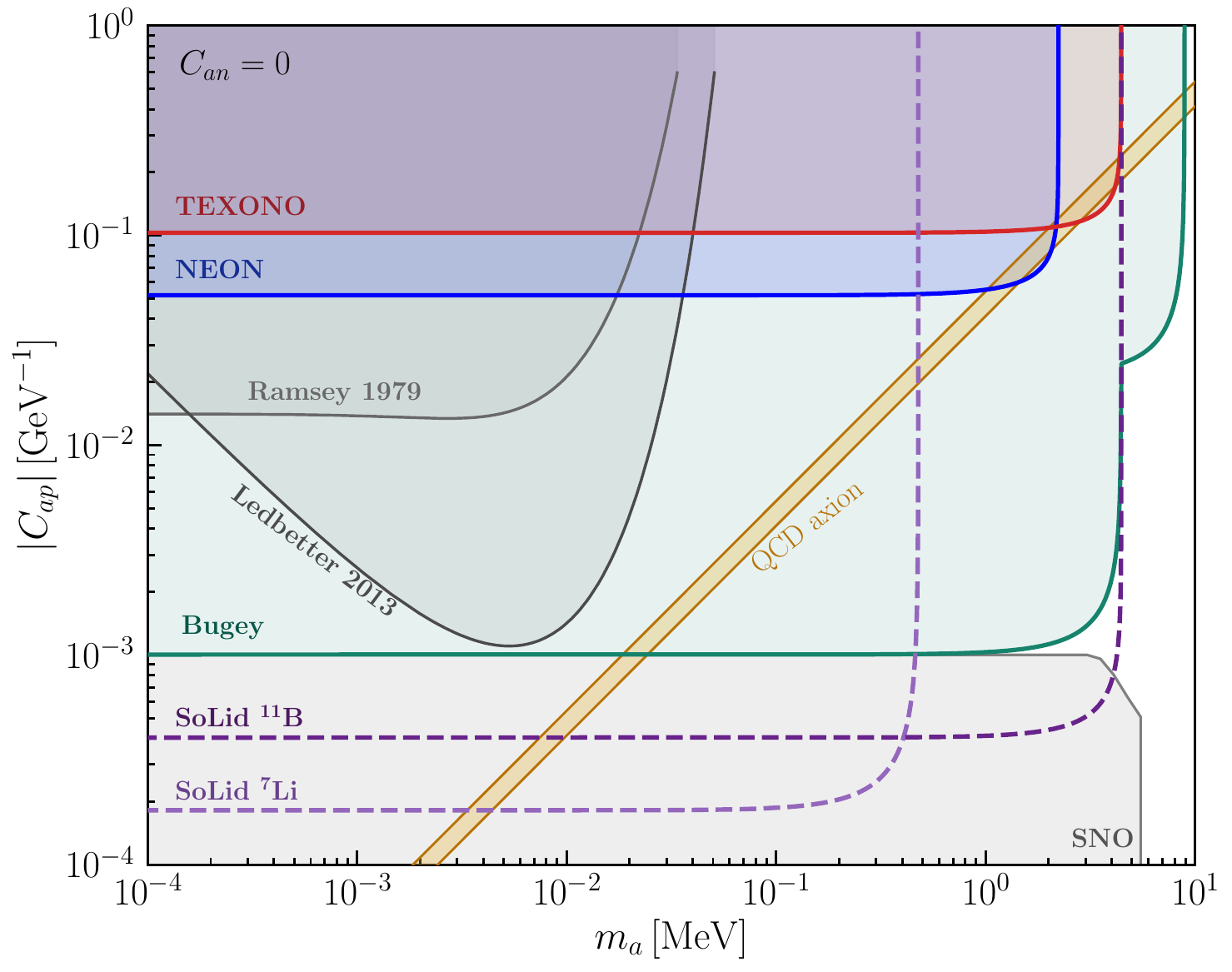}
    \includegraphics[width=0.49\textwidth]{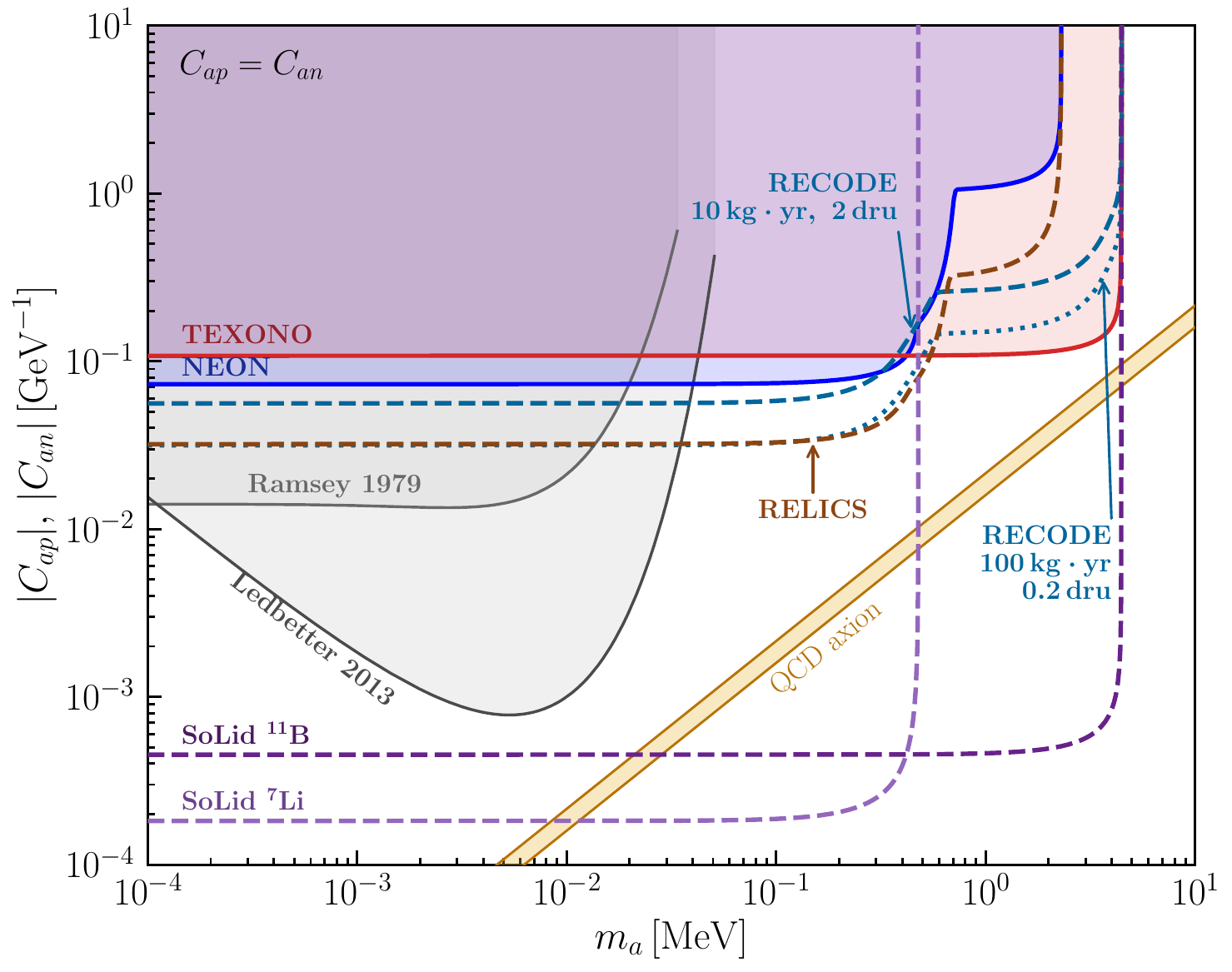}
    \caption{The 90\% C.L. constraints on pure axion-proton coupling $C_{ap}$ (left) and pure isoscalar coupling $C_{ap}=C_{an}$ (right) from NEON, TEXONO, and Bugey-5 experiments, and projected sensitivities from SoLid, RECODE and RELICS. Existing constraints from SNO~\cite{Bhusal2021} and fifth-force~\cite{Ramsey:1979bzw,Ledbetter:2012xd} are shown as grey shaded regions. We also show the benchmark QCD axion bands in yellow.}
    \label{fig:NEON_Cap}
\end{figure*}
\begin{figure}[!htb]
    \centering
    \includegraphics[width=\columnwidth]{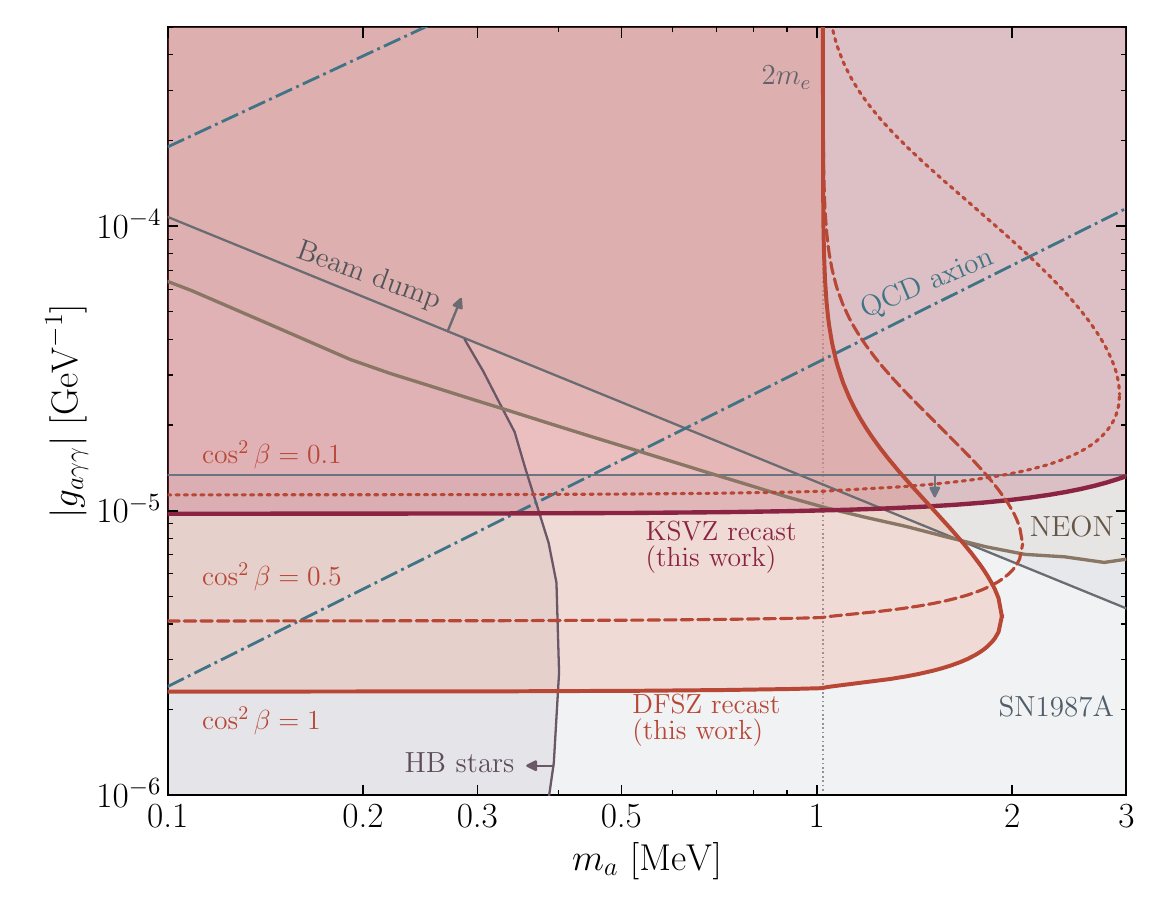}
    \caption{Recast of Bugey-5 constraints on the
    axion-photon coupling for KSVZ-like and DFSZ-like (with different $\cos^2\beta$)
     coupling assignments.
     We also show existing limits from beam dump~\cite{Dolan2017ALP}, HB stars~\cite{Carenza2020HB}, NEON collaboration~\cite{NEON:2024kwv} and SN1987A~\cite{Lucente2020SN1987A}.
    The QCD axion band is taken from Ref.~\cite{DiLuzio:2020wdo}.}
    \label{fig:bugey-photon-recast}
\end{figure}
\textit{\textbf{Constraints on axion---}}
To search for photons from inverse Compton scattering, we analyze the
published reactor-on-minus-off single-hit spectrum of the NEON detector-6
module~\cite{NEON:2024kwv}. We model the full NEON detector with \texttt{Geant4}~\cite{Geant4:2003,Geant4:2006,Geant4:2016}, and simulate the propagation and energy deposition of gamma from axion scattering in the detector. We use the angular differential cross section to model the angular distribution of the emitted photon, and obtain the distribution of reconstructed energy and the detection efficiency for single-hit events according to the selection criteria in NEON~\cite{NEON:2024kwv}. We then construct a Gaussian likelihood against the observed data and background. See the Supplemental Material~\cite{SM} for details of the simulation and likelihood analysis.
% See Appendix~\ref{sec:simulation_NEON} for details of the simulation and Appendix~\ref{sec:likelihood} for details of the likelihood analysis. 
We find $np$ capture dominates the NEON constraints; this can be seen from Eq.~\eqref{eq:xstot} where $\sigma_T\propto E_a^2$. 

We also perform a parallel analysis of the TEXONO combined H1 spectrum from
periods~II--V~\cite{TEXONO:2009knm}. Because its $3$--$8$~MeV analysis window
lies above the $np$ line, TEXONO instead probes the $4.444$ and
$4.4745$~MeV $^{11}\mathrm{B}^*$ transitions, which are dominated by $C_{ap}$
and $C_{an}$, respectively.

For axion-induced deuteron dissociation, we use neutral-current-like event data from Bugey-5 experiment with heavy-water target~\cite{Riley1999Bugey}, where $a+d\to n+p$ induced by
$^{11}\mathrm{B}^*$ axions mimics antineutrino breakup. Comparing the measured single-neutron rate with the Standard Model prediction yields an upper bound on the axion-induced
event rate (see the Supplemental Material~\cite{SM} for details).

The resulting 90\% C.L. limits on axion-nucleon couplings are shown in Fig.~\ref{fig:NEON_Cap} alongside existing
constraints from SNO~\cite{Bhusal2021} and fifth-force~\cite{Ramsey:1979bzw,Ledbetter:2012xd} (see the Supplemental Material~\cite{SM} for constraints on $C_{an}$ and the contribution from axion lines). The QCD axion band in each panel lies between the central KSVZ prediction and the DFSZ benchmark~\cite{GrillidiCortona:2015jxo}. Unlike solar axions in SNO, which become trapped in the Sun at large couplings, reactor axions freely
escape the core across the entire parameter space shown. We do not show supernova
axion bounds from Kamiokande-II~\cite{Lella2024}, as nuclear breakup and
reabsorption near the axio-sphere are expected to strongly attenuate the flux
in this coupling regime~\cite{Haxton:2026pty}.

For pure proton coupling, Bugey-5 completely closes the open region above SNO
and excludes the benchmark QCD axion band up to $m_a \lesssim 8.9$~MeV in the
absence of non-hadronic decays. In the isoscalar limit $C_{ap}=C_{an}$,
deuteron dissociation from isovector axion coupling vanishes, invalidating both SNO and Bugey-5 constraints; here NEON
and TEXONO set the leading laboratory bounds for $m_a \gtrsim 0.02$~MeV.

To confront the cosmological triangle~\cite{DentEtAl2020,Brdar:2020dpr}, we recast the Bugey-5 bound into the axion-photon coupling for
benchmark KSVZ-like and DFSZ-like models in Fig.~\ref{fig:bugey-photon-recast}. In these frameworks, the nucleon
couplings $C_{aN} = c_N/(2f_a)$ and the low-energy photon coupling
$g_{a\gamma\gamma} = \frac{\alpha}{2\pi f_a}(E/N - 1.92)$ are fixed by
the same decay constant $f_a$~\cite{GrillidiCortona:2015jxo}, with $E/N = 0$
($c_e = 0$) for KSVZ and $E/N = 8/3$ ($c^0_{d,s,b}=c_e = \cos^2\beta/3$) for
DFSZ~\cite{AristizabalSierra:2020rom,DiLuzio:2020wdo}. Varying $m_a$ and $f_a$
independently, we map the Bugey-5 exclusion onto $|g_{a\gamma\gamma}|$
while incorporating in-flight decays $a\to\gamma\gamma$ and $a\to e^+e^-$, see
the Supplemental Material~\cite{SM} for details. This yields a
cosmology-independent exclusion of the entire cosmological triangle for KSVZ
and nearly all DFSZ benchmarks; the DFSZ limit weakens only as
$\cos^2\beta \to 0$, where $c_p \simeq c_n$ reduces the isovector cross section. Imposing the QCD axion mass relation
$m_a f_a \simeq 5.70\,\mathrm{MeV\,GeV}$ excludes $m_a \simeq 0.025$--$3.3$~MeV
for KSVZ and $0.015$--$1.02$~MeV for $\cos^2\beta = 1$ DFSZ.

\textit{\textbf{Conclusions and prospects---}}
We have established reactor-based limits on purely hadronic axion-nucleon
couplings, showing that Bugey-5 deuteron-dissociation data close the remaining
Turner window above SNO for pure proton coupling and exclude the cosmological
triangle for benchmark KSVZ and DFSZ models, while NEON and TEXONO set the
leading bounds on isoscalar couplings above $30$~keV via inverse Compton-like
scattering.

Near-term reactor experiments can substantially extend this reach,
particularly in the isoscalar limit and as independent cross-checks of
Bugey-5, as illustrated by the projected sensitivities in
Fig.~\ref{fig:NEON_Cap}.
Upcoming coherent-scattering detectors such as RECODE~\cite{Yang:2024RECODE}
and RELICS~\cite{Cai:2024RELICS,Xie:2026RELICSPrototype}, adopting their
benchmark exposures and backgrounds~\cite{Dai:2025kai,Wang:2025RELICS}, will
moderately improve inverse Compton sensitivity. Much larger gains are possible
via resonant axion absorption in SoLid~\cite{SoLid:2020cen}: its
% $^6\mathrm{LiF}:\mathrm{ZnS(Ag)}$ 
$^6$LiF:ZnS(Ag)
screens contain $5\%$
$^7\mathrm{Li}$~\cite{Vacheret2023SoLid,Vercaemer:2018cxx} capable of
resonantly absorbing $478$~keV $^7\mathrm{Li}^*$ axions, and adding a boron
target would similarly probe Doppler-broadened $^{11}\mathrm{B}^*$ lines,
improving sensitivity by orders of magnitude across both isovector and
isoscalar couplings. Finally, dedicated reanalyses searching for axion-induced
breakup of natural deuterium in hydrogen-rich reactor scintillators---such as
SoLid, PROSPECT~\cite{Andriamirado2021PROSPECT},
STEREO~\cite{Allemandou2018STEREO}, NEOS~\cite{Ko2017NEOS},
DANSS~\cite{Alekseev2018DANSS} and Krasnoyarsk~\cite{Kozlov:1999ct}---offer a practical near-term avenue to further
constrain hadronic axions with existing datasets.

\section*{Acknowledgements}
We thank Yifan Chen, Henry Wong, Lei Wu and Litao Yang for useful correspondence. HL and ZL 
are supported by the 
National Natural Science Foundation of China (NSFC) under Grant No.\ 12275128.
NS is supported by the NSFC Project Nos. 12475110, 12347105, 12441504, and 12447101.

\bibliography{reactoraxion}

\clearpage
\onecolumngrid

\begin{center}
\textbf{\large Toward Closing the Turner Window and the Cosmological Triangle with Reactor Axions}
\vspace{0.05in}
\\
{ \it \large Supplemental Material}\\
\end{center}
%\vspace{1em}

\setcounter{section}{0}
\setcounter{subsection}{0}
\setcounter{equation}{0}
\setcounter{figure}{0}
\setcounter{table}{0}

\setcounter{secnumdepth}{2}

\renewcommand{\thesection}{S\arabic{section}}
\renewcommand{\thesubsection}{\thesection.\arabic{subsection}}
\renewcommand{\theequation}{S\arabic{equation}}
\renewcommand{\thefigure}{S\arabic{figure}}
\renewcommand{\thetable}{S\arabic{table}}

\renewcommand{\theequation}{S\arabic{equation}}
\renewcommand{\thefigure}{S\arabic{figure}}
\renewcommand{\thetable}{S\arabic{table}}
\renewcommand{\bibnumfmt}[1]{[#1]}
\renewcommand{\citenumfont}[1]{#1}

\setcounter{page}{1}

This Supplemental Material provides the theoretical derivations, nuclear inputs,
and experimental analysis details supporting the main text. Specifically, we
present our nuclear shell-model calculations for $^7\mathrm{Li}^*$ and
$^{11}\mathrm{B}^*$ transitions, complete nonrelativistic cross-section
derivations for inverse Compton-like scattering and axion-induced deuteron
dissociation, and \texttt{Geant4} detector simulations alongside the likelihood
analyses for NEON, TEXONO, Bugey-5, and future projections. We also detail the
recast of the Bugey-5 limits onto the axion-photon coupling plane for
benchmark KSVZ and DFSZ models, incorporating in-flight axion decays.

\section{Axion production from nuclear transitions}
\label{app:anuc-transitions}

Excited nuclei in a reactor core can deexcite through electromagnetic transitions by emitting photons. In the presence of the axion-nucleon interaction, an analogous nuclear transition may proceed through axion emission. 
For axion emission through magnetic M$L$ transitions, 
the axion emission rate $\Gamma_a$ can be related to the photon transition rate 
$\Gamma_\gamma$ as 
(see e.g., Refs.~\cite{TEXONO:2006spf,AristizabalSierra:2020rom}) 
\begin{equation}\label{eq:MJ rate}
   \left( \frac{\Gamma_a}{\Gamma_\gamma}\right)_{\text ML}=\frac{1}{\pi\alpha}\left(\frac{1}{1+\delta^2}\right)\left(\frac{L}{L+1}\right)\left(\frac{k}{q}\right)^{2L+1}
   \left(\frac{g^0_{aN}\kappa+g^{1}_{aN}}{(\mu_0-1/2)\kappa+(\mu_1-\eta)}\right)^2\,,
\end{equation}
where $k$ and $q$ are the axion and photon momenta, respectively,
$\delta$, $\eta$ and $\kappa$ are nuclear-structure dependent parameters, 
$L$ is the multi-polarity of the transition, and
$\mu_0=\mu_p+\mu_n\simeq0.88$ and $\mu_1=\mu_p-\mu_n\simeq4.71$ 
are the isoscalar and isovector nucleon magnetic moments, respectively. 

For a thermal neutron capture on a proton, the corresponding isovector M1 transition rate is~\cite{TEXONO:2006spf,AristizabalSierra:2020rom}
\begin{equation}
   \left( \frac{\Gamma_a}{\Gamma_\gamma}\right)_{np}=\frac{1}{2\pi\alpha}\left(\frac{k}{q}\right)^3\left(\frac{g^{1}_{aN}}{\mu_1}\right)^2\,.
\end{equation} 

We now calculate the nuclear-structure parameters for the $^{11}$B decays
$8920\to4445$, $4445\to0$, $6742\to4445$ and $8920\to0$ keV, and the $^7$Li decay $478\to0$ keV.
The boron branches connect $5/2^-_2\to5/2^-_1$, $5/2^-_1\to3/2^-_1$, $7/2^-_1\to5/2^-_1$ and $5/2^-_2\to3/2^-_1$, respectively; the lithium branch connects
$1/2^-_1\to3/2^-_1$. 

We diagonalize the complete $0p$ shell above an inert $^4$He core using
the \texttt{BIGSTICK} code~\cite{anuc:BIGSTICK}. We take three benchmark Hamiltonians--the
Cohen--Kurath potential interaction (CKPOT)~\cite{anuc:CohenKurath1965},
the $p$-shell restriction of YSOX~\cite{anuc:YSOX2012}, and their
updated public interaction~\cite{anuc:Yoshida2018}.

With $\tau_3(p)=+1$ and $\tau_3(n)=-1$, define dimensionless reduced
transition matrix elements
\begin{align}
 S_{p,n}&=\left\langle f\left\Vert
   \sum_{j\in p,n}\frac{\boldsymbol\sigma_j}{2}
   \right\Vert i\right\rangle, &
 L_{p,n}&=\left\langle f\left\Vert
   \sum_{j\in p,n}\mathbf l_j\right\Vert i\right\rangle,
 \label{eq:anuc-rmes}\\
 \kappa&=\frac{S_p+S_n}{S_p-S_n}, &
 \eta&=-\frac{L_p-L_n}{2(S_p-S_n)}.
 \label{eq:anuc-ratios}
\end{align}
These are off-diagonal matrix elements involving both nuclear states. Each matrix element is obtained by summing contributions from transitions between single-particle orbitals. We retain the sign of each contribution so that contributions can reinforce or cancel one another correctly. 

\begin{table*}[!htb]
\caption{One-body shell-model results. $S_p,S_n$, $\kappa$, and $\eta$
are dimensionless.
$\Delta E_{\rm calc}$ is the calculated level difference, whereas
$\Gamma_{M1}$ and $\delta_{\rm calc}$ use the measured photon energy.
}
\label{tab:anuc-results}
\begin{ruledtabular}
\setlength{\extrarowheight}{1.5pt}
\begin{tabular}{llrrrrrrr}
Transition & Interaction & $S_p$ & $S_n$ & $\kappa$ & $\eta$
 & $\delta_{\rm calc}$ & $\Gamma_{M1}$ [eV] & $\Delta E_{\rm calc}$ [MeV]\\
\hline
$^{11}$B $8920\to4445$
 & CKPOT & $+0.05295$ & $+0.46087$ & $-1.260$ & $+0.444$
 & $-0.00108$ & $0.0985$ & $3.757$\\
 & YSOX ($p$ only) & $+0.01310$ & $+0.48488$ & $-1.056$ & $-0.046$
 & $+0.00047$ & $0.174$ & $3.556$\\
 & Updated Yoshida & $+0.12297$ & $+0.16639$ & $-6.665$ & $+2.902$
 & $-3.347$ & $4.12\!\times\!10^{-5}$ & $4.366$\\
\hline
$^{11}$B $4445\to0$
 & CKPOT & $+0.75706$ & $-0.08184$ & $+0.805$ & $+0.667$
 & $+0.2040$ & $0.5382$ & $4.348$\\
 & YSOX ($p$ only) & $+0.80507$ & $-0.05752$ & $+0.867$ & $+0.371$
 & $+0.1793$ & $0.6556$ & $5.395$\\
 & Updated Yoshida & $+0.74483$ & $+0.04738$ & $+1.136$ & $+0.741$
 & $+0.2464$ & $0.3809$ & $4.445$\\
\hline
$^{11}$B $6742\to4445$
 & CKPOT & $+0.12225$ & $+0.02989$
 & $+1.647$ & $+11.764$ & $-0.09955$
 & $0.001480$ & $1.497$\\
 & YSOX ($p$ only) & $+0.00932$ & $+0.09338$
 & $-1.222$ & $-14.015$ & $-0.01847$
 & $0.009876$ & $1.161$\\
 & Updated Yoshida & $+0.11579$ & $+0.10778$
 & $+27.912$ & $+116.632$ & $-0.1061$
 & $0.002762$ & $1.956$\\
\hline
$^{11}$B $8920\to0$
 & CKPOT & $+0.03409$ & $+0.59140$
 & $-1.122$ & $-0.309$ & $-0.03236$
 & $2.140$ & $8.105$\\
 & YSOX ($p$ only) & $+0.00679$ & $+0.85297$
 & $-1.016$ & $+0.057$ & $-0.02437$
 & $4.258$ & $8.952$\\
 & Updated Yoshida & $-0.06947$ & $+0.63190$
 & $-0.802$ & $+0.019$ & $+0.04895$
 & $3.091$ & $8.811$\\
\hline
$^7$Li $478\to0$
 & CKPOT & $-1.12872$ & $+0.00528$ & $+0.991$ & $-0.135$
 & $+0.00784$ & $0.00528$ & $1.979$\\
 & YSOX ($p$ only) & $-1.09675$ & $+0.03573$ & $+0.937$ & $-0.225$
 & $+0.00746$ & $0.00541$ & $2.348$\\
 & Updated Yoshida & $-1.14690$ & $-0.00756$ & $+1.013$ & $-0.172$
 & $+0.00768$ & $0.00542$ & $0.055$\\
\end{tabular}
\end{ruledtabular}
\end{table*}

Table~\ref{tab:anuc-results} shows that odd proton number does not
determine the transition spin response: lithium and the boron
$4445\to0$ branch are proton dominated, whereas the CKPOT and
restricted-YSOX $8920\to4445$ amplitudes are neutron dominated.
Even neutron number does not force $S_n=0$ in an excited-state
transition. The large updated-fit $8920\to4445$ ratios arise from the small
difference $S_p-S_n\simeq-0.0434$, rather than large spin matrix elements.
For lithium, substantial neutron orbital motion also invalidates the
stronger single-active-proton assumption $\eta=+1/2$.

For the $8920\to4445$ boron branch, the measured photon fraction for the specific transition is
$(3.17\pm0.13)\%$ and $\delta=+0.72\pm0.40$~\cite{anuc:Gribble2022}.
Combining this fraction with the adopted total radiative width
$4.368(21)$ eV~\cite{anuc:Kelley2012} gives a branch width
$\Gamma_{\gamma,\rm br}\simeq0.1385$ eV. Its central M1 component is
$\Gamma_{\gamma,\rm br}/(1+\delta^2)\simeq0.0912$ eV. CKPOT reproduces
that central M1 value most closely. The updated Yoshida predicts a total branch
photon width far below the measurement, despite the level spacing being the closest. We therefore choose the measured $\delta=0.72$ and, with $\kappa$ and $\eta$ given from CKPOT predictions.

For the $4445\to0$ boron branch, the ground-state photon fraction is $100\%$ and
$\Gamma_{\gamma,\rm br}=0.55(5)$ eV~\cite{anuc:ENSDFB11,anuc:Kelley2012}.
We use Bell et al.'s working value $\delta=+0.19(3)$~\cite{anuc:Bell1968}, converted to the
Steffen--Krane convention in Ref.~\cite{anuc:Gribble2022}. These inputs
give $\Gamma_{M1}=0.531(49)$ eV and $\Gamma_{E2}=0.0192(61)$ eV.
CKPOT predicts $\Gamma_{M1}=0.538$ eV and total photon width $0.561$ eV,
and reproduces the working mixing ratio. The YSOX and updated-fit total
widths are $0.677$ and $0.404$ eV. We therefore choose $\delta=0.19$ and, with $\kappa$ and $\eta$ from CKPOT predictions.

For the $6742\to4445$ boron branch, the adopted $M1$ width is
$0.0090(22)$ eV~\cite{anuc:ENSDFB11}. For $8920\to0$, the measured
branching fraction and mixing ratio~\cite{anuc:Gribble2022} give
$\Gamma_{M1}=4.227(21)$ eV using the adopted total radiative width~\cite{anuc:Kelley2012}.
YSOX ($p$ only) gives the closest $M1$ widths for both branches. We therefore use its $\kappa$
and $\eta$ values, and adopt $\delta=0$ for $6742\to4445$ based on the ENSDF $M1$ assignment~\cite{anuc:ENSDFB11} and the measured central value $\delta=-0.023$ for $8920\to0$~\cite{anuc:Gribble2022}.

For lithium, the adopted widths give
$\Gamma_{M1}=6.30(31)$ meV and $|\delta|=0.00724(28)$, without determining
the sign of $\delta$~\cite{anuc:Tilley2002}. The widths predicted by different models roughly agree with each other, and are
$14$--$16\%$ lower than the measurement. All three models predict an energy level that deviates substantially from the realistic value. We take $\delta=0$, and $\kappa$ and $\eta$ values from CKPOT, while other choices will give quantitatively similar results for axion. Since all models yield small $S_n$, we do not calculate constraints based on neutron-only couplings for lithium. 

The transition channels adopted in this work and the corresponding nuclear parameters are summarized in Table~\ref{tab:reactor_transition}.

\begin{table*}[!htb]
    \centering
    \caption{Summary of the nuclear transition channels considered in this work.
    Inputs for the fission lines and $np$ capture are taken from
    Refs.~\cite{TEXONO:2006spf,Lou:2026peo,TEXONO:2005fmk}.
    For $^7$Li and $^{11}$B, we use the  nuclear parameters computed from the shell model.}
    \label{tab:reactor_transition}
    \renewcommand{\arraystretch}{1.2}
    \begin{tabular}{ccccc}
        \toprule
        Channel & $E_\gamma~[\mathrm{keV}]$ & Transition & $Y_\gamma
        ~[\mathrm{fission}^{-1}]$ & $(\delta,\eta,\kappa)$\\
        \midrule
        $^{91}\mathrm{Y}^{*}\rightarrow{}^{91}\mathrm{Y}+\gamma/a$ & $555$ & $M4(9/2^{+}\rightarrow1/2^{-})$ & $0.024$ & $(0,\,-3,\,1)$\\
        $^{97}\mathrm{Nb}^{*}\rightarrow{}^{97}\mathrm{Nb}+\gamma/a$ & $743$ & $M4(1/2^{-}\rightarrow9/2^{+})$ & $0.055$ & $(0,\,-3,\,1)$\\
        $^{135}\mathrm{Xe}^{*}\rightarrow{}^{135}\mathrm{Xe}+\gamma/a$ & $526$ & $M4(11/2^{-}\rightarrow3/2^{+})$ & $0.0097$ & $(0,\,1,\,-1)$\\
        $^{137}\mathrm{Ba}^{*}\rightarrow{}^{137}\mathrm{Ba}+\gamma/a$ & $662$ & $M4(11/2^{-}\rightarrow3/2^{+})$ & $0.0042$ & $(0,\,1,\,-1)$\\
        ${}^{10}\mathrm{B}(n,\alpha){}^{7}\mathrm{Li}^{*}\rightarrow{}^{7}\mathrm{Li}+\gamma/a$ & $478$ & $M1+E2(1/2^{-}\rightarrow3/2^{-})$ & $0.28$ & $(0,\,-0.135,\,0.991)$\\
        $^{11}\mathrm{B}^*(4445)\to^{11}\mathrm{B}+\gamma/a$ & $4444$ &  $M1+E2(5/2^-\to3/2^-)$ & $1.43\times10^{-5}$ & (0.19,\,0.667,\,0.805) \\
        $^{11}\mathrm{B}^*(8920)\to^{11}\mathrm{B}^*(4445)+\gamma/a$ & $4474.5$ &  $M1+E2(5/2^-\to5/2^-)$ & $1.65\times10^{-7}$ & (0.72,\,0.444,\,-1.260) \\
        $^{11}\mathrm{B}^*(6742)\to{}^{11}\mathrm{B}^*(4445)+\gamma/a$
        & $2296.6$ & $M1(7/2^-\to5/2^-)$
        & $1.98\times10^{-6}$ & $(0,\,-14.015,\,-1.222)$ \\
        $^{11}\mathrm{B}^*(8920)\to{}^{11}\mathrm{B}+\gamma/a$
        & $8916.7$ & $M1+E2(5/2^-\to3/2^-)$
        & $2.82\times10^{-6}$ & $(-0.023,\,0.057,\,-1.016)$ \\
        $p+n\rightarrow d+\gamma/a$ & $2230$ & Isovector $M1$ & $0.25$ & -- \\
        
        \bottomrule
    \end{tabular}
\end{table*}

\section{Derivation of the inverse Compton axion-nucleus scattering cross section}

Here we provide a detailed derivation of the axion-nucleus 
non-resonant scattering cross section in the limit 
where the nucleus is non-relativistic (NR). 
To our knowledge, this is the first consistent 
derivation of this cross section in the NR limit.
The inverse Compton-like process is
\begin{equation}
    a(\boldsymbol{k})+A(\boldsymbol{0})\to A(\boldsymbol k-\boldsymbol q)+\gamma(\boldsymbol q,\lambda)\,,
\end{equation}
where $A$ denotes the target nucleus $T$ with mass $m_T$ , charge $Ze$ and ground-state spin $J$. The target is initially at rest and recoils with momentum $\boldsymbol k -\boldsymbol q$ in the final state. The incoming axion has four-momentum $(E_a,\boldsymbol k)$, while the outgoing photon has four-momentum $(\omega, \boldsymbol q)$ and $\lambda=1,2$ labels its polarizations.

We start from the one-body interaction. The Lagrangian for a nucleon field $N=p,n$ is 
\begin{equation}
    \mathcal{L}_N=\bar{N}(i\gamma^\mu D_\mu-m_N)N+\frac{1}{2}(\partial_\mu a)^2-\frac{1}{2}m^2_aa^2-\frac{1}{4}F_{\mu\nu}F^{\mu\nu}+C_{aN}\partial_\mu a\bar{N}\gamma^\mu\gamma^5 N-\frac{e\kappa_N}{4m_N}\bar{N}\sigma^{\mu\nu}NF_{\mu\nu}\,,
    \label{eq:LN}
\end{equation}
where $A^\mu=(\Phi,\boldsymbol{A})$ is the photon field, $D_\mu=\partial_\mu+ieQ_NA_\mu$with the nucleon charges $Q_p=1$ and $Q_n=0$. $\kappa_N=\mu_N-Q_N$, where $\mu_p=2.793$ and $\mu_n=-1.913$ are the proton and neutron magnetic moment in units of the nuclear magneton, respectively~\cite{RevModPhys.97.025002}.

With the Lagrangian in Eq.~\eqref{eq:LN}, the Euler-Lagrange equation for a nucleon $N$ is
\begin{equation}\label{eq:nucleon_EL}
    \left[i\gamma^\mu D_\mu-m_N+C_{aN}\partial_\mu a\gamma^\mu\gamma^5-\frac{e\kappa_N}{4m_N}\sigma^{\mu\nu}F_{\mu\nu}\right]N=0\,.
\end{equation}
Multiplying $\gamma_0$, the Dirac kinetic term becomes
\begin{equation}
    \gamma^0i\gamma^\mu D_\mu=i\partial_t-eQ_N\Phi-\boldsymbol{\alpha}\cdot(\boldsymbol{p}_N-eQ_N\boldsymbol{A})\,,
\end{equation}
where $\boldsymbol{\alpha}=\gamma^0\boldsymbol{\gamma}$, $\boldsymbol{p}_N=-i\nabla$ is the canonical momentum of the nucleon and we introduce the mechanical momentum as $\boldsymbol{\pi}_N=\boldsymbol{p}_N-eQ_N\boldsymbol{A}$. With definitions of the electric field $\boldsymbol{E}=-\dot{\boldsymbol{A}}-\nabla\Phi$, magnetic field $\boldsymbol{B}=\nabla\times\boldsymbol{A}$ and $\boldsymbol{\Sigma}=\mathrm{diag}(\boldsymbol{\sigma_N},\boldsymbol{\sigma_N})$, where $\boldsymbol{\sigma}_N$ is the nucleon Pauli spin operator, the nucleon-photon magnetic moment interaction becomes
$\sigma^{\mu\nu}F_{\mu\nu}=2(i\boldsymbol{\alpha}\cdot\boldsymbol{E}-\boldsymbol{\Sigma}\cdot\boldsymbol{B})$.
Isolating the time derivative in Eq.~\eqref{eq:nucleon_EL} gives $i\partial_tN=h_N N$, with the single-nucleon Dirac Hamiltonian
\begin{equation}
    h_N=m_N \gamma^0+\boldsymbol{\alpha}\cdot\boldsymbol{\pi}_N+eQ_N\Phi-C_{aN}(\dot{a}\gamma^5+\boldsymbol{\alpha}\gamma^5\cdot\nabla a)+\frac{e\kappa_N}{2m_N}\gamma^0(i\boldsymbol{\alpha}\cdot\boldsymbol{E}-\boldsymbol{\Sigma}\cdot\boldsymbol{B})\,.
\end{equation}

In the Dirac representation, we can write the NR nucleon spinor as $N=e^{-im_Nt}(\phi,\chi)^T$, where $\phi\gg\chi$. Then the Dirac equation can be written as
\begin{equation}\label{eq:Dirac_equation}
\begin{split}
    i\partial_t\phi&=(eQ_N\Phi-C_{aN}\boldsymbol{\sigma}_N\cdot\nabla a-\frac{e\kappa_N}{2m_N}\boldsymbol{\sigma}_N\cdot\boldsymbol{B})\phi+(\boldsymbol{\sigma}_N\cdot\boldsymbol{\pi}_N-C_{aN}\dot{a}+\frac{ie\kappa_N}{2m_N}\boldsymbol{\sigma}_N\cdot\boldsymbol{E})\chi\,,\\
    i\partial_t\chi&=(\boldsymbol{\sigma}_N\cdot\boldsymbol{\pi}_N-C_{aN}\dot{a}-\frac{ie\kappa_N}{2m_N}\boldsymbol{\sigma}_N\cdot\boldsymbol{E})\phi+(eQ_N\Phi-C_{aN}\boldsymbol{\sigma}_N\cdot\nabla a+\frac{e\kappa_N}{2m_N}\boldsymbol{\sigma}_N\cdot\boldsymbol{B}-2m_N)\chi\,.
\end{split}
\end{equation}
Solving it in the NR limit we have $i\partial_t\phi=h_N^{\rm NR}\phi$, where the NR Hamiltonian
\begin{equation}
    h_N^{\rm NR}=eQ_N\Phi-C_{aN}\boldsymbol{\sigma}_N\cdot\nabla a-\frac{e\kappa_N}{2m_N}\boldsymbol{\sigma}_N\cdot\boldsymbol{B}+\frac{1}{2m_N}(\boldsymbol{\sigma}_N\cdot\boldsymbol{\pi}_N-C_{aN}\dot{a})^2+\mathcal{O}(m_N^{-2})\,.
    \label{eq:hNcompact}
\end{equation}
The electric part of the Pauli interaction contributes only at order $1/m_N^2$ and beyond, which is ignored. 
Expanding Eq.~\eqref{eq:hNcompact} explicitly, the one-body NR Hamiltonian reads
\begin{equation}
    h_N^{\rm NR}=\frac{\boldsymbol{p}_N^2}{2m_N}+h^{\rm NR}_{aN}+h^{\rm NR}_{a\gamma N}+h^{\rm NR}_{\gamma N}+\mathcal{O}(m_N^{-2},C^2_{aN})\,,
\end{equation}
where the axion-nucleon Hamiltonian is
\begin{equation}
h_{aN}^{\rm NR}=-C_{aN}\boldsymbol\sigma_N\cdot\nabla a-\frac{C_{aN}}{2m_N}\{\boldsymbol{\sigma}_N\cdot\boldsymbol{p_N},\dot{a}\}+\mathcal{O}\left(m_N^{-2}\right)\,.
\end{equation}
The second term is sub-leading suppressed by $m_N^{-1}$, which we will neglect in the following calculation. The electromagnetic nucleon Hamiltonian in Eq.~\eqref{eq:hNcompact} is 
\begin{equation}\label{eq:photon hamiltonian}
    h^{\rm NR}_{\gamma N} =eQ_N\Phi-\frac{eQ_N}{2m_N}\{\boldsymbol{p}_N, \boldsymbol{A}\}-\frac{e\mu_N}{2m_N}\boldsymbol{\sigma}_N\cdot\boldsymbol{B}
   +\mathcal{O}\left(e^2,m^{-2}_N\right)\,,
\end{equation}
The direct four-point contact interaction between axion, photon and the nucleon in Eq.~\eqref{eq:hNcompact} is
\begin{equation}
    h^{\rm NR}_{a\gamma N}=\frac{eQ_NC_{aN}}{m_N}\dot{a}\boldsymbol{\sigma}_N\cdot\boldsymbol{A}\,,
\end{equation}
which vanishes for neutron with zero electric charge.

For a nucleus containing $A$ nucleons, we sum up the one-body interactions in Eq.~\eqref{eq:hNcompact} over all nucleons. 
The axion-nuclear Hamiltonian is
\begin{equation}
    H_a^{\rm NR} = \sum_jh^{\rm NR}_{aN_j}=-\sum^A_j\left(C_{ap}P_j^{(p)}+C_{an}P_j^{(n)}\right)\boldsymbol{\sigma}_j\cdot\nabla a(\boldsymbol{r}_j)\,,
\end{equation}
where $P_j^{(p)}$ and $P_j^{(n)}$ are the proton and neutron projectors ($P_j^{(p)}=1$ if the $j$-th nucleon is a proton and vanishes otherwise). The photon-nuclear Hamiltonian is
\begin{equation}\label{eq:gamma_hamiltonian}
    H^{\rm NR}_{\gamma }=\sum^A_jeQ_j\Phi_j(\boldsymbol{r}_j)-\sum^A_j\frac{eQ_j}{2m_N}\{\boldsymbol{p}_j, \boldsymbol{A}(\boldsymbol{r}_j)\}
    -\sum^A_j\frac{e}{2m_N}\left(\mu_pP_j^{(p)}+\mu_nP_j^{(n)}\right)\boldsymbol{\sigma}_j\cdot\boldsymbol{B}(\boldsymbol{r}_j)\,.
\end{equation}
The first term couples the nucleon charge density to the scalar
potential. The second and third terms describe the couplings of the
convection and spin-magnetization currents to the electromagnetic
field, respectively.
The four-point contact interaction is
\begin{equation}
    H^{\rm NR}_{a\gamma N}=\sum_{j\in p}^Z\frac{eC_{ap}}{m_N}\dot{a}(\boldsymbol{r_j})\boldsymbol{\sigma}_j\cdot\boldsymbol{A}(\boldsymbol{r}_j)\,,
\end{equation}
where the summation is performed only over protons. 

To separate the motion of the nucleus as a whole from the motion of its
constituents, we write
\begin{equation}
    \boldsymbol r_j=\boldsymbol R_{\rm cm}+\boldsymbol\rho_j,
    \qquad
    \boldsymbol p_j=\frac{m_N}{m_T}\boldsymbol P+\boldsymbol p_j',
    \qquad
    \boldsymbol P=\sum_{j=1}^A\boldsymbol p_j ,
\end{equation}
where $\boldsymbol R_{\rm cm}$ and $\boldsymbol P$ are the nuclear
center-of-mass coordinate and momentum, and $\boldsymbol\rho_j$ and
$\boldsymbol p_j'$ are intrinsic variables. 
We keep the center-of-mass dependence of the field exact and expand
in the intrinsic displacement $\boldsymbol{\rho}_j$, so the field at
$\boldsymbol{R}_{\rm cm}$ is the zeroth-order term and its linear
variation across the nucleus is the first-order correction. For a generic external field $F$, this expansion gives
\begin{equation}
    F(\boldsymbol r_j)=F(\boldsymbol R_{\rm cm})+(\boldsymbol \rho_j\cdot\nabla) F(\boldsymbol R_{\rm cm})+...
\end{equation}
For example, $
e^{-i\boldsymbol q\cdot\boldsymbol r_j}
=
e^{-i\boldsymbol q\cdot\boldsymbol R_{\rm cm}}
\left[1-i\boldsymbol q\cdot\boldsymbol\rho_j
+\mathcal O\!\left((qR_{\rm nuc})^2\right)\right]
$, where $R_{\rm nuc}$ is
the nuclear radius. For axion energy up to a few MeV and the nuclear radius of a few fm, the long-wavelength limit $kR_{\rm nuc},\ qR_{\rm nuc}\ll1$ serves as a good approximation.
For the momentum decomposition, the intrinsic momentum $\boldsymbol{p}'_j$ is characterized by the nuclear Fermi momentum, giving $\boldsymbol{p}'_j\sim\mathcal{O}(100~\rm MeV)$~\cite{Moniz:1971mt,Liu:2021mfl}, which is much larger than the center-of-mass momentum $\boldsymbol{P}$ in the NR limit. We therefore treat $\boldsymbol{p}'_j$ as zeroth order and $\boldsymbol{P}$ as first order in the following expansions.

For the axion-involved interactions, we only retain the leading term in the field expansion. Summing over all nucleons, the corresponding axion-nuclear Hamiltonian becomes
\begin{equation}
    H_{a}^{\rm NR}=-\left(\sum^A_j\left(C_{ap}P_j^{(p)}+C_{an}P_j^{(n)}\right)\boldsymbol{\sigma}_j\right)\cdot\nabla a(\boldsymbol{R}_{\rm cm})=-\boldsymbol{O}_a\cdot\nabla a(\boldsymbol{R}_{\rm cm})\,,
\end{equation}
where we sum the nucleon spin into the total proton and neutron spin $\boldsymbol S_{p,n}=\frac{1}{2}\sum_jP_j^{(p,n)}\boldsymbol\sigma_j$ and define the axion operator as
\begin{equation}\label{eq:axion_operator}
    \boldsymbol O_a\equiv\sum^A_j\left(C_{ap}P_j^{(p)}+C_{an}P_j^{(n)}\right)\boldsymbol{\sigma}_j=2(C_{ap}\boldsymbol{S}_p+C_{an}\boldsymbol{S}_n)\,.
\end{equation}
The four-point contact interaction becomes
\begin{equation}
    H^{\rm NR}_{a\gamma N}=\frac{e}{m_N}\dot{a}(\boldsymbol{R}_{\rm cm})\left(\sum_{j\in p}^ZC_{ap}\boldsymbol{\sigma}_j\right)\cdot\boldsymbol{A}(\boldsymbol{R}_{\rm cm})=\frac{e}{m_N}\dot{a}(\boldsymbol{R}_{\rm cm})\boldsymbol O_c\cdot\boldsymbol{A}(\boldsymbol{R}_{\rm cm})\,,
\end{equation}
where we define $\boldsymbol O_c\equiv2C_{ap}\boldsymbol{S}_p$.

The zeroth-order spatial expansion also suffices for the spin-magnetization term in Eq.~\eqref{eq:gamma_hamiltonian}, while for the convection term, the leading contribution to the anticommutator involves the intrinsic nucleon momenta rather than the nuclear center-of-mass momentum. To capture the electromagnetic response of the nucleus, we therefore retain terms up to first order in the expansion, which yields
\begin{equation}
\label{eq:gamma_hamiltonian_expansion}
\begin{split}
H_\gamma^{\rm NR}
&\simeq \sum_j^A eQ_j\Phi_j(\boldsymbol{R}_{\rm cm})
 - \frac{Ze}{2m_T}
   \bigl\{\boldsymbol{P},\boldsymbol{A}(\boldsymbol{R}_{\rm cm})\bigr\} - \frac{e}{m_N}
   \left(\sum_j^A Q_j\boldsymbol{p}'_j\right)
   \cdot\boldsymbol{A}(\boldsymbol{R}_{\rm cm})
\\
&\quad - \frac{e}{2m_N}\sum_j^A Q_j
   \bigl\{\boldsymbol{p}'_j,
   (\boldsymbol{\rho}_j\cdot\nabla)
   \boldsymbol{A}(\boldsymbol{R}_{\rm cm})\bigr\} - \frac{e}{m_N}
   \bigl(\mu_p\boldsymbol{S}_p+\mu_n\boldsymbol{S}_n\bigr)
   \cdot\boldsymbol{B}(\boldsymbol{R}_{\rm cm}) \,.
\end{split}
\end{equation}
In the following, we work in the radiation gauge,
where $\Phi=0$ and $\nabla\cdot\mathbf A=0$. Here, we restrict to the scenario where the axion energy is far from resonance, and the target nucleus remains in its ground state; resonant axion absorption will be dealt with separately.

The leading intrinsic convection term in Eq.~\eqref{eq:gamma_hamiltonian_expansion} is proportional to $\sum_j Q_j\boldsymbol p_j'$, which is odd under parity and its matrix elements will vanish within the ground-state multiplet. 
The first-order intrinsic convection term contains the tensor
$T_{kl}^{(j)}\equiv\{p'_{j,l},\rho_{j,k}\}$ contracted with
$\partial_k A_l$. We decompose it into an antisymmetric part, a trace,
and a symmetric traceless part,
\begin{equation}
T_{kl}^{(j)}
=
\bigl(\rho_{j,k}p'_{j,l}-\rho_{j,l}p'_{j,k}\bigr)
+\frac{\delta_{kl}}{3}T_{mm}^{(j)}
+S_{kl}^{(j)} ,
\end{equation}
where $S_{kl}^{(j)}$ is symmetric and traceless. The commutator
$[p'_{j,l},\rho_{j,k}]$ in the decomposition is proportional to $\delta_{kl}$, so it
cancels in the antisymmetric part. The trace term is proportional to
$\boldsymbol{\nabla}\cdot\boldsymbol{A}$ and vanishes in radiation gauge.
The symmetric traceless tensor $S_{kl}^{(j)}$ is odd under time
reversal because $\boldsymbol{p}'_j$ changes sign while
$\boldsymbol{\rho}_j$ is unchanged. For $J\geq 1$, the Wigner--Eckart
theorem implies that within the ground-state spin multiplet,
$S_{kl}^{(j)}$ is proportional to the spin quadrupole
$\{J_k,J_l\}/2-\delta_{kl}\boldsymbol{J}^2/3$. This quadrupole is
even under time reversal, so time-reversal symmetry forces the real
coefficient of proportionality to vanish. For $J<1$, the rank-two
matrix elements vanish by the angular-momentum selection rule.
The antisymmetric part is
$\epsilon_{klm}(\boldsymbol{\rho}_j\times\boldsymbol{p}'_j)_m$.
Its contraction with $\partial_k A_l$ therefore gives the magnetic
field. Writing $\mathcal{P}_J$ for the projector onto the ground-state
spin multiplet, we obtain
\begin{equation}
\begin{split}
\mathcal{P}_J T_{kl}^{(j)}
\,\partial_k A_l(\boldsymbol{R}_{\rm cm})\mathcal{P}_J
&=
\mathcal{P}_J
\bigl[(\boldsymbol{\rho}_j\times\boldsymbol{p}'_j)
\cdot\boldsymbol{B}(\boldsymbol{R}_{\rm cm})\bigr]
\mathcal{P}_J .
\end{split}
\end{equation}

We define the total proton orbital angular momentum and the nuclear magnetic operator as
\begin{equation}
    \boldsymbol{L}_p\equiv\sum_{j\in p}\boldsymbol{\rho}_j\times\boldsymbol{p}_j'\,,\quad
    \boldsymbol{O}_m\equiv \boldsymbol{L}_p+2\mu_p\boldsymbol{S}_p+2\mu_n\boldsymbol{S}_n\,.
\end{equation}
Combining the orbital contribution from the intrinsic
convection current with the spin-magnetization term,
we obtain the effective photon-nuclear Hamiltonian
within the ground-state spin multiplet
\begin{equation}
    H^{\rm NR}_\gamma\simeq-\frac{Ze}{2m_T}\{\boldsymbol{P}, \boldsymbol{A}(\boldsymbol{R}_{\rm cm})\}-\frac{e}{2m_N}\boldsymbol{O}_m\cdot\boldsymbol{B}(\boldsymbol R_{\rm cm})\equiv H^{\rm NR}_{\rm conv}+H^{\rm NR}_{\rm mag}
\end{equation}

\begin{figure}[t]
    \centering
    \includegraphics[width=0.7\linewidth]{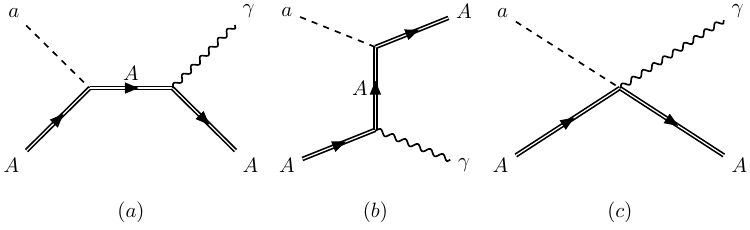}
    \caption{Feynman diagrams contributing to the inverse Compton-like scattering process $a+A\to A+\gamma$: (a) the $s$-channel process, (b) the $u$-channel process, and (c) the four-point contact interaction.}
    \label{fig:FD_detection_NR}
\end{figure}

Using second-order perturbation theory, the non-relativistic amplitude for the inverse Compton-like process is given by
\begin{equation}\label{eq:app_matrix}
\mathcal{M}_{\rm NR}=\sum_{M=-J}^J\left(\frac{\bra{f}H^{\rm NR}_{\gamma}\ket{JM}\bra{JM}H^{\rm NR}_{a}\ket{i}}{E_i-E_{0_s}+i0}
+\frac{\bra{f}H^{\rm NR}_{a}\ket{JM}\bra{JM}H^{\rm NR}_{\gamma}\ket{i}}{E_i-E_{0_u}+i0}\right)
+\bra{f}H^{\mathrm{NR}}_{a\gamma}\ket{i}\,.
\end{equation}
The first two terms in Eq.~\eqref{eq:app_matrix} are distinguished by time ordering; The first term describes the $s$ channel in Fig.~\ref{fig:FD_detection_NR} (a), where the axion is absorbed before the photon is emitted, while the second term describes the $u$ channel where the photon is emitted first before axion absorption. The third term corresponds to the four point contact interaction illustrated in Fig.~\ref{fig:FD_detection_NR} (c). As the nuclear recoil energy is small, in the denominator, $E_i-E_{0_s}=E_a-k^2/(2m_T)\simeq E_a$ for the $s$ channel, and $E_i-E_{0_u}=-\omega-\omega^2/(2m_T)\simeq -E_a$ for the $u$ channel.

To calculate the amplitude, we expand the axion and photon fields as
\begin{align}
a(x) &= \int \frac{\mathrm{d}^3\boldsymbol{\ell}}{(2\pi)^3}
    \frac{1}{\sqrt{2E_\ell}}
    \bigl[a_\ell e^{-i\ell\cdot x} + a_\ell^\dagger e^{i\ell\cdot x}\bigr]\,,\\
A^\mu(x) &= \sum_{\lambda'=1}^{2}\int \frac{\mathrm{d}^3\boldsymbol{\ell}}{(2\pi)^3}
    \frac{1}{\sqrt{2\omega_\ell}}
    \bigl[\epsilon^\mu_{\lambda'}(\ell)c_{\ell\lambda'}e^{-i\ell\cdot x}
    + \epsilon^{\mu *}_{\lambda'}(\ell)c_{\ell\lambda'}^\dagger e^{i\ell\cdot x}\bigr]\,,
\end{align}
and evaluate the matrix elements in Eq.~\eqref{eq:app_matrix}. For example, in the $s$-channel process, the axion matrix element is
\begin{equation}
    \bra{JM}H^{\rm NR}_a\ket{i}=-\frac{i}{\sqrt{2E_a}}\bra{JM}\boldsymbol{O}_a\cdot\boldsymbol k e^{i\boldsymbol k \cdot \boldsymbol R_{\rm cm}}\ket{i}\,,
\end{equation}
where the phase factor $e^{i\boldsymbol{k}\cdot\boldsymbol{R}_{\rm cm}}$ gives rise to a momentum-conserving delta function, which we factor out for convenience.

For photon-nuclear interaction, the $s$-channel convection matrix element is 
\begin{equation}
    \bra{f}H^{\rm NR}_{\rm conv}\ket{JM}=-\frac{Ze}{2m_T\sqrt{2\omega}}\bra{f}\{\boldsymbol{P}, \boldsymbol{\epsilon}^*_\lambda e^{-i\boldsymbol q\cdot\boldsymbol R_{\rm cm}}\}\ket{JM}\,.
\end{equation}
The anticommutator gives the sum of the nuclear momenta immediately before
and after photon emission, contracted with $\boldsymbol\epsilon_\lambda^*$.
Factoring out the momentum-conserving delta function and using
$\boldsymbol q\cdot\boldsymbol\epsilon_\lambda^*=0$, we obtain
\begin{equation}
    \bra{f}H_{\rm conv}^{\rm NR}\ket{JM}
    =
    -\frac{Ze}{m_T\sqrt{2\omega}}\,
    \boldsymbol k\cdot\boldsymbol\epsilon_\lambda^*\,
    \delta_{M_fM}\,,
\end{equation}
where $M_f$ is the magnetic quantum number of the final-state nucleus.
Similar calculations show that the $u$-channel convection term is proportional to $\boldsymbol q\cdot \boldsymbol\epsilon^*$ and the corresponding matrix element vanishes. 
Combining the axion current and the electromagnetic current, the convection matrix element gives
\begin{equation}
    \mathcal M_{\rm conv}^\lambda\simeq\frac{iZe}{m_T\sqrt{2E_a\,2\omega}}\,\frac{\boldsymbol k\cdot\boldsymbol\epsilon_\lambda^{*}}{E_a}\bra{f}\boldsymbol k\cdot\boldsymbol O_a\ket{i}\,.
\end{equation}

We apply the same formalism to the spin-magnetization current, which gives the matrix element
\begin{equation}\label{eq:matrix_magnetic}
    \mathcal M_{\rm mag}^\lambda\simeq \frac{e}{2m_N\sqrt{2E_a\,2\omega}}\times
    \sum^J_{M=-J}\left(\frac{\bra{f}\boldsymbol O_m\cdot\boldsymbol b_\lambda\ket{JM}\bra{JM}\boldsymbol O_a\cdot\boldsymbol k\ket{i}}{E_a}
    +\frac{\bra{f}\boldsymbol O_a\cdot\boldsymbol k\ket{JM}\bra{JM}\boldsymbol O_m\cdot\boldsymbol b_\lambda\ket{i}}{-E_a}\right)\,,
\end{equation}
where we have defined $\boldsymbol b_\lambda\equiv \boldsymbol q\times\boldsymbol\epsilon_\lambda^{*}$.
The intermediate-state sum in Eq.~\eqref{eq:matrix_magnetic} runs over
the nuclear ground-state spin multiplet, so both operators can be
evaluated within that multiplet. For $J>0$, the Wigner--Eckart theorem
makes each vector operator proportional to $\boldsymbol J$, with the
coefficient fixed by its $z$ component in the state with $M=J$.
Writing $\langle S_{p,n}\rangle
=\bra{J,J}S_{p,n}^z\ket{J,J}$ and $\langle L_{p}\rangle
=\bra{J,J}L_{p}^z\ket{J,J}$, we define  $\mathcal A_a\equiv C_{ap}\langle S_p\rangle+C_{an}\langle S_n\rangle$, $\mathcal A_m\equiv\langle L_{p}\rangle/2+\mu_p\langle S_p\rangle+\mu_n\langle S_n\rangle$.
Within this multiplet, $\boldsymbol O_a$ and $\boldsymbol O_m$ are
represented by $2\mathcal A_a\boldsymbol J/J$ and
$2\mathcal A_m\boldsymbol J/J$, respectively. Since $2A_m$ corresponds to the nuclear magnetic
moment in the one-body approximation, we adopt
$\mathcal{A}_m=\mu_T/2$ in our numerical calculation, where
$\mu_T$ is the experimentally measured nuclear
magnetic moment in units of the nuclear magneton. The two time
orderings then combine into the commutator
$[\boldsymbol J\cdot\boldsymbol b_\lambda,\boldsymbol J\cdot\boldsymbol k]
=i\boldsymbol J\cdot(\boldsymbol b_\lambda\times\boldsymbol k)$,
giving
\begin{equation}
    \mathcal M_{\rm mag}^\lambda
    \simeq\frac{2ie\mathcal A_m\mathcal A_a}
          {J^2m_NE_a\sqrt{2E_a\,2\omega}}\,
    \bra{f}
        \boldsymbol J\cdot(\boldsymbol b_\lambda\times\boldsymbol k)
    \ket{i}.
\end{equation}

Continue evaluating the matrix element of four-point contact interaction yields
\begin{equation}
    \mathcal{M}_{\rm ct}^\lambda=-\frac{2ieE_a\mathcal{A}_{c}}{Jm_N\sqrt{2E_a2\omega}}\bra{f}\boldsymbol{J}\cdot\boldsymbol{\epsilon}^*_\lambda\ket{i}\,,
\end{equation}
where we define $\mathcal{A}_c\equiv C_{ap}\langle S_p\rangle$. 
The contact matrix element vanishes for $C_{ap}=0$.

Combining the convection, magnetic, and contact amplitudes gives the total  amplitude is
$\mathcal M_{\rm NR}^{\lambda}
=\mathcal M_{\rm conv}^\lambda+\mathcal M_{\rm mag}^\lambda+\mathcal M_{\rm ct}^\lambda
$. For an unpolarized target, we average over initial nuclear spin $M_i$ and sum over final nuclear spin $M_f$
and $\lambda$
\begin{equation}
    \overline{|\mathcal M_{\rm NR}|^2}
    =\frac{1}{2J+1}
      \sum_{M_i=-J}^{J}\sum_{M_f=-J}^{J}\sum_{\lambda=1}^{2}
      \left|\mathcal M_{\rm NR}^{\lambda}\right|^2 .
\end{equation}
Using the spin trace
$\operatorname{Tr}_J(J_rJ_s)/(2J+1)=J(J+1)\delta_{rs}/3$
and the polarization sum
$\sum_{\lambda=1}^{2}\epsilon_{\lambda,r}\epsilon_{\lambda,s}^*
=\delta_{rs}-\hat q_r\hat q_s$, we obtain
\begin{equation}
\begin{aligned}
    \overline{|\mathcal M_{\rm NR}|^2}
    &=\frac{e^2}{3}\frac{J+1}{J}\biggl[
      \frac{\omega k^2}{m_N^2E_a^3}
      \frac{\mathcal A_m^2\mathcal A_a^2}{J^2}(1+c^2)
      +\frac{Z^2k^4}{m_T^2E_a^3\omega}\mathcal A_a^2s^2\\
    &\qquad+\frac{2E_a}{m_N^2\omega}\mathcal A_c^2
      -\frac{2Zk^2}{m_Tm_NE_a\omega}
       \mathcal A_a\mathcal A_cs^2
      -\frac{4k}{m_N^2E_a}
       \frac{\mathcal A_m\mathcal A_a\mathcal A_c}{J}c
      \biggr],
\end{aligned}
\end{equation}
where $c\equiv \cos\theta=\hat{\boldsymbol k}\cdot\hat{\boldsymbol q}$, $s\equiv \sin\theta$.

The amplitude $\mathcal{M}_{\rm NR}$ is defined using NR normalized nuclear states and includes the external axion and photon field normalizations. It therefore has mass dimension $-2$. With this convention, the differential cross section is
\begin{equation}
    \frac{d\sigma_T}{d\Omega_\gamma}=\frac{\omega^2}{4\pi^2v_a}\frac{\overline{|\mathcal{M}_{\rm NR}|^2}}{1+(\omega-k\cos\theta)/m_T}\,,
\end{equation}
where $v_a=k/E_a$. With the approximation $\omega\simeq E_a$, the differential cross section is
\begin{equation}\label{eq:angle distribution}
    \frac{d\sigma_T}{d\Omega_\gamma}\simeq\frac{\alpha}{3\pi v_a}\frac{J+1}{J}\left[\frac{k^2}{m^2_N}\frac{\mathcal{A}^2_m\mathcal{A}^2_a}{J^2}(1+c^2)
    +\frac{Z^2k^4}{m^2_TE^2_a}\mathcal{A}_a^2s^2+\frac{2E_a^2}{m^2_N}\mathcal{A}^2_c
    -\frac{2Zk^2}{m_Tm_N}\mathcal{A}_a\mathcal{A}_cs^2
    -\frac{4kE_a}{m^2_N}\frac{\mathcal{A}_m\mathcal{A}_a\mathcal{A}_c}{J}c\right]\,,
\end{equation}
Integrating over $\Omega_\gamma$, we have the total cross section
\begin{equation}
\label{eq:app_sigmatot}
        \sigma_T=\frac{8\alpha}{9v_a}\frac{J+1}{J}\left[\frac{2k^2}{m_N^2}\frac{\mathcal{A}^2_m\mathcal{A}^2_a}{J^2}+\frac{Z^2k^4}{m_T^2E^2_a}\mathcal{A}^2_a
        +\frac{3E^2_a}{m^2_N}\mathcal{A}^2_c-\frac{2Zk^2}{m_Nm_T}\mathcal{A}_a\mathcal{A}_c\right]\,.
\end{equation}
As a sanity check, Eq.~\eqref{eq:app_sigmatot} can also reproduce the cross section for $\gamma+p\to p+a$ or the reverse process, which agrees with the full relativistic calculation by treating proton as the propagator in the NR limit.

For the numerical evaluation of the cross sections, we adopt the ground-state nuclear spin quantum numbers, the proton and neutron spin expectation values, and experimentally
measured nuclear magnetic moments listed in Table~\ref{tab:nuclear_spin}.
\begin{table*}[!htb]
\centering
\caption{Ground-state nuclear spins and proton and neutron spin expectation
values for the target isotopes considered in the nonresonant scattering
process. The spin expectation values are taken from
Ref.~\cite{Hoferichter:2020osn} and nuclear magnetic moments are taken from Ref.~\cite{stone2019table}.}
\label{tab:nuclear_spin}
\begin{minipage}{0.55\linewidth}
\begin{ruledtabular}
\setlength{\extrarowheight}{1.5pt}
\begin{tabular}{lrcrrr}
Isotope & $Z$ & $J^\pi$ & $\langle S_p\rangle$ & $\langle S_n\rangle$ & $\mu_T$\\
\hline
$^{23}\mathrm{Na}$  & 11 & $3/2^+$ & $ 0.224$ & $ 0.024$ & $ 2.2175$ \\
$^{73}\mathrm{Ge}$  & 32 & $9/2^+$ & $ 0.032$ & $ 0.439$ & $ -0.8782$ \\
$^{127}\mathrm{I}$  & 53 & $5/2^+$ & $ 0.346$ & $ 0.031$ & $ +2.8087$ \\
$^{129}\mathrm{Xe}$ & 54 & $1/2^+$ & $ 0.010$ & $ 0.329$ & $ -0.7780$ \\
$^{131}\mathrm{Xe}$ & 54 & $3/2^+$ & $-0.009$ & $-0.272$ & $ +0.6918$ \\
$^{133}\mathrm{Cs}$ & 55 & $7/2^+$ & $-0.343$ & $ 0.001$ & $ +2.5778$ \\
\end{tabular}
\end{ruledtabular}
\end{minipage}
\end{table*}

\section{Detector simulation and response for NEON and TEXONO}
\label{sec:simulation_NEON}

Here we show the details of detector simulations for NEON and TEXONO experiments.

The NEON detector is located at a baseline of about $23.7\ \mathrm{m}$ from the core of Hanbit nuclear power reactor and consists of six NaI(Tl) crystals immersed in a liquid-scintillator veto detector~\cite{NEON:2022hbk,NEON:2024bsc,NEON:2024kwv}. The upgraded NEON array contains six cylindrical NaI(Tl) crystals with a common diameter of $3$ inches. DET-1 and DET-3 are modeled with a length of $4$ inches, while DET-2 and DET-4–6 have a length of $8$ inches, giving a total target mass of approximately $16.7\ \mathrm{kg}$~\cite{NEON:2024bsc}. The cylinders are placed in a $3\times2$ array with parallel longitudinal axes.

In the simulation, the six crystals are arranged approximately in a $3\times2$ array with parallel longitudinal axes. The liquid-scintillator region is approximated by a cubic volume with a side length of $95\ \mathrm{cm}$, corresponding to the inner dimension inferred from the reported $100\ \mathrm{cm}$ external size and $2.5\ \mathrm{cm}$ acrylic thickness~\cite{NEON:2024bsc}. The PMTs and external passive shielding are not included in our simulation.

The photon production point is sampled uniformly within DET-6, and the nuclear recoil is neglected so that the photon energy $\omega=E_a$. In the nominal simulation, we assume that the incident axion propagates along the longitudinal axis of D6. 
The photon direction is determined from the complete angular dependence of the cross section in Eq.~\eqref{eq:angle distribution}. 
We first generate photons isotropically in \texttt{Geant4} and then reweight the simulated events using this angular distribution at each axion mass, transition energy, and coupling.

The energy depositions are recorded separately in each NaI crystal and in the liquid scintillator. The deposited energy $E_{\rm dep}$ is converted to a photoelectron count through the Poisson distribution~\cite{NEON:2022hbk}
\begin{equation}
    N_{\text{pe}}=\text{Pois}(E_{\text{dep}}\times LY)\,,
\end{equation}
where $LY$ denotes the light yield of the NaI crystals. We use 27.9 PE/keVee for DET-6~\cite{NEON:2024bsc}. The reconstructed energy for an event is $E_{\text{rec}}=N_{\text{pe}}/LY$.

An event is accepted in DET-6 when $E_{\text{rec}}>3~\rm keV$.
Among the accepted events, an event is classified as multiple-hit if at least one of the other NaI crystals records more than four photoelectrons or if the liquid-scintillator energy deposit exceeds $80\ \mathrm{keV}$. Otherwise, the event is classified to be a single-hit event~\cite{NEON:2024kwv}. For photons produced by scattering axions from a given nuclear
transition $i$, the single-hit probability in reconstructed energy bin $j$ is
\begin{equation}
    r_{ji} = \frac{N_{ji,\text{single-hit}}}{N_{\mathrm{tot},i}}\,,
\end{equation}
where $N_{ji,\text{single-hit}}$ counts simulated photons that pass the DET-6 single-hit selection and are reconstructed in bin $j$, and $N_{\mathrm{tot},i}$ is the total number of photons simulated for that transition. 
% We include $r_{ji}$ as the signal efficiency in the likelihood analysis.
For reconstructed-energy bin $j$, the expected  single-hit event rate from axion signals, summing over all axion production channels is
\begin{equation}
    s_j(C_{aN},m_a)=\frac{1}{\Delta E_j}\sum_ir_{ji}R_i(C_{aN},m_a)\,,
\end{equation}
where $R_{i}$ is taken from Eq.~\eqref{eq:detectionrate}.

\begin{figure}[t]
    \centering
    \includegraphics[width=0.49\linewidth]{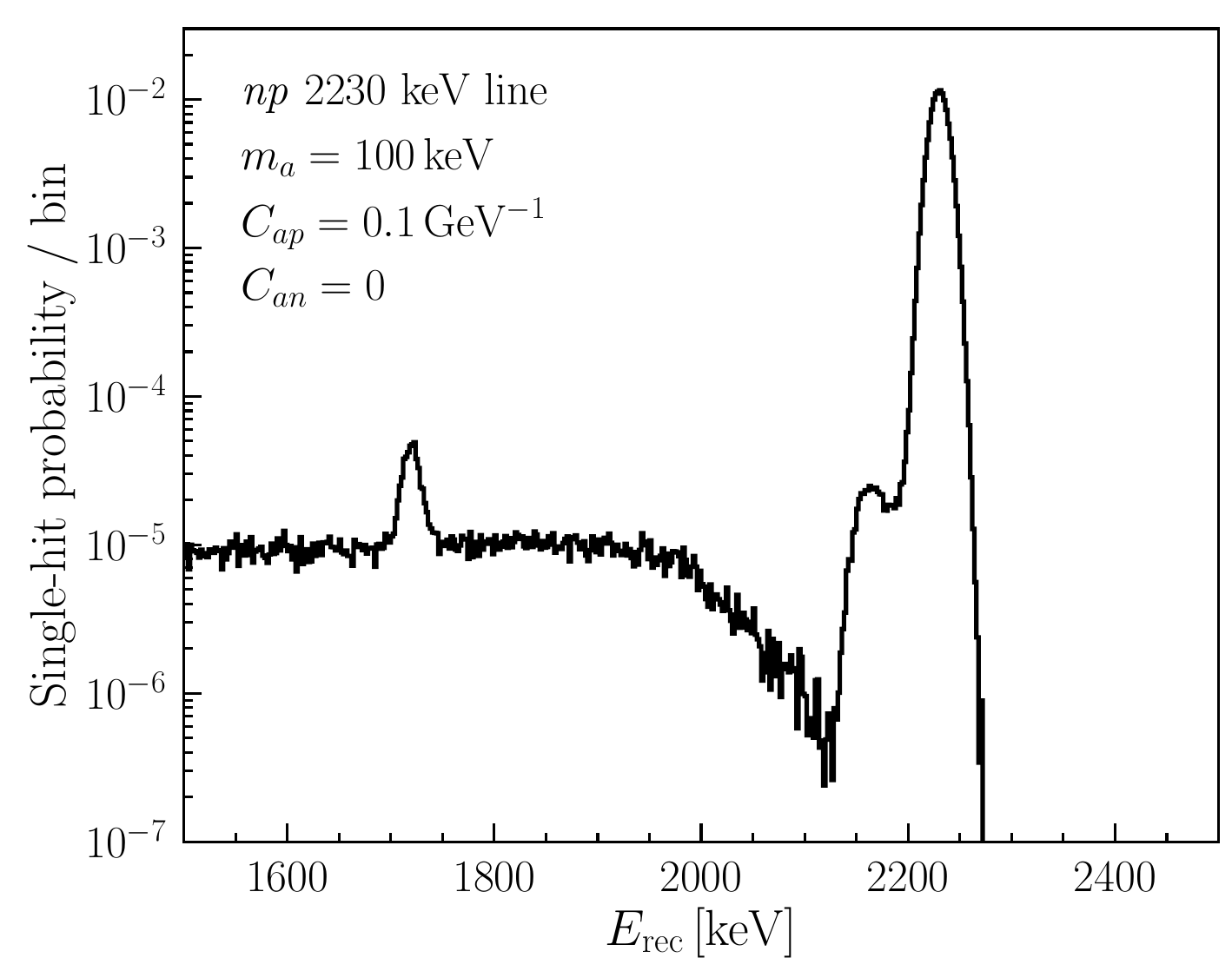}
    \includegraphics[width=0.49\linewidth]{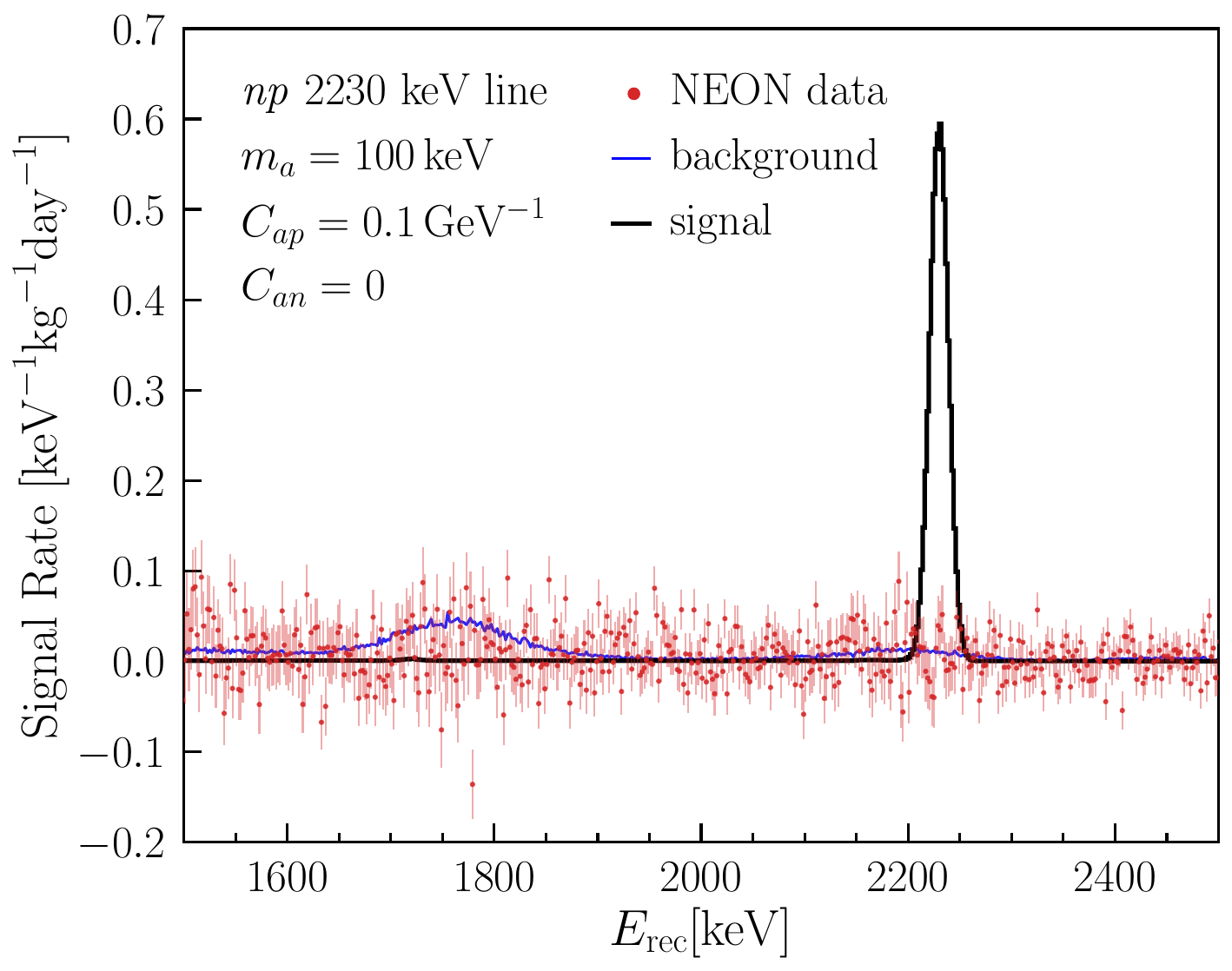}
    \caption{\textit{Left: }The simulated NEON DET-6 single-hit probability for the $np$ 2230 keV transition line. The simulated response is binned to match the binning of the published NEON event spectrum~\cite{NEON:2024kwv}. \textit{Right:} The expected NEON DET-6 single-hit signal rate from axions produced in the $np$ 2230 keV transition (black), compared with the reactor-on-minus-off data (red) and the expected background (blue)~\cite{NEON:2024kwv}. In both panels, we take $m_a=100$ keV, $C_{ap}=0.1\;\mathrm{GeV}^{-1}$ and $C_{an}=0$. }
    \label{fig:NEON_single_hit_response}
\end{figure}

As an example, Fig.~\ref{fig:NEON_single_hit_response} shows the NEON DET-6 single-hit probability per reconstructed-energy bin for the $np$ 2230 keV transition line and the axion signal rate, assuming a pure proton coupling and $m_a=100$ keV. The case for pure neutron coupling behaves similarly. Higher-energy photons are more likely to escape DET-6 and deposit energy elsewhere in the detector, increasing the likelihood of
multiple-hit events. For the $np$ line at $2230\,\mathrm{keV}$, the
single-hit probability summed over all reconstructed energy bins is
approximately $14\%$.

The TEXONO detector was located about 28 m from the Kuo-Sheng reactor core~\cite{TEXONO:2009knm}. We use the TEXONO CsI(Tl) data collected during data-taking periods II–V between February 2003 and February 2008. Its array configuration varied between periods and reached 100 CsI(Tl) modules, with a total mass of 187 kg by the end of data-taking. Each module has a hexagonal cross section with a side length of 2 cm, a length of 40 cm, and a mass of approximately 1.87 kg. For the photon simulations here, we use the final array as a representative geometry. We select 38 central crystals and the longitudinal interval 4–36 cm as the fiducial source region, corresponding to the 57 kg fiducial mass reported for period V~\cite{TEXONO:2009knm}.

Similar to NEON simulations, we generate photons uniformly within the selected region and transported through the full array. We take the incident axion direction along the crystal axes, and the angular distribution of photons follow from the differential cross section in Eq.~\eqref{eq:angle distribution}.

Following the TEXONO event selection~\cite{TEXONO:2009knm}, we classify
an event as H1 if exactly one crystal has an energy deposition above
$10~\mathrm{keV}$ and the reconstructed longitudinal position in that
crystal satisfies $4~\mathrm{cm}<Z<36~\mathrm{cm}$. Events with two or
more crystals above the energy threshold are classified as multiple-hit
events. In the simulation, we estimate $Z$ from the energy-weighted
mean of the interaction positions within the crystal. We smear this
position with a root-mean-square (RMS) width of $1.3~\mathrm{cm}$ before
applying the fiducial $Z$ cut. We reconstruct the energy by Gaussian
smearing of the total energy deposited in the crystal, using a
fractional RMS resolution of approximately $3\%$ at $4.4745~\mathrm{MeV}$,
as inferred from Ref.~\cite{TEXONO:2009knm}. For $m_a=100~\mathrm{keV}$
and pure neutron coupling, photons produced by the conversion of
axions from the $4474.5~\mathrm{keV}$ $^{11}\mathrm{B}^{*}$ transition
are reconstructed as H1 events with probabilities of $4.7\%$ in the
$4.0$--$4.5~\mathrm{MeV}$ bin and $3.5\%$ in the
$4.5$--$5.0~\mathrm{MeV}$ bin.

\section{Likelihood analysis}
\label{sec:likelihood}

We use the published NEON DET-6 single-hit data~\cite{NEON:2024kwv} and TEXONO H1 data~\cite{TEXONO:2009knm} to place constraints on axion. Let $D_j$ and $B_j$ denote the published data and its expected background rate in bin $j$, with uncertainties $u_{D_j}$ and $u_{B_j}$, the test statistic is 
\begin{equation}
    \chi^2(C_{aN},m_a)=\sum_{j-\rm th\,bin}\frac{[D_j-B_j-s_j(C_{aN},m_a)]^2}{u^2_{D_j}+u^2_{B_j}}\,.
\end{equation}
The 90\% confidence-level upper limit is determined from $\Delta \chi^2=2.71$ 

\begin{figure}[t]
    \centering
    \includegraphics[width=0.49\linewidth]{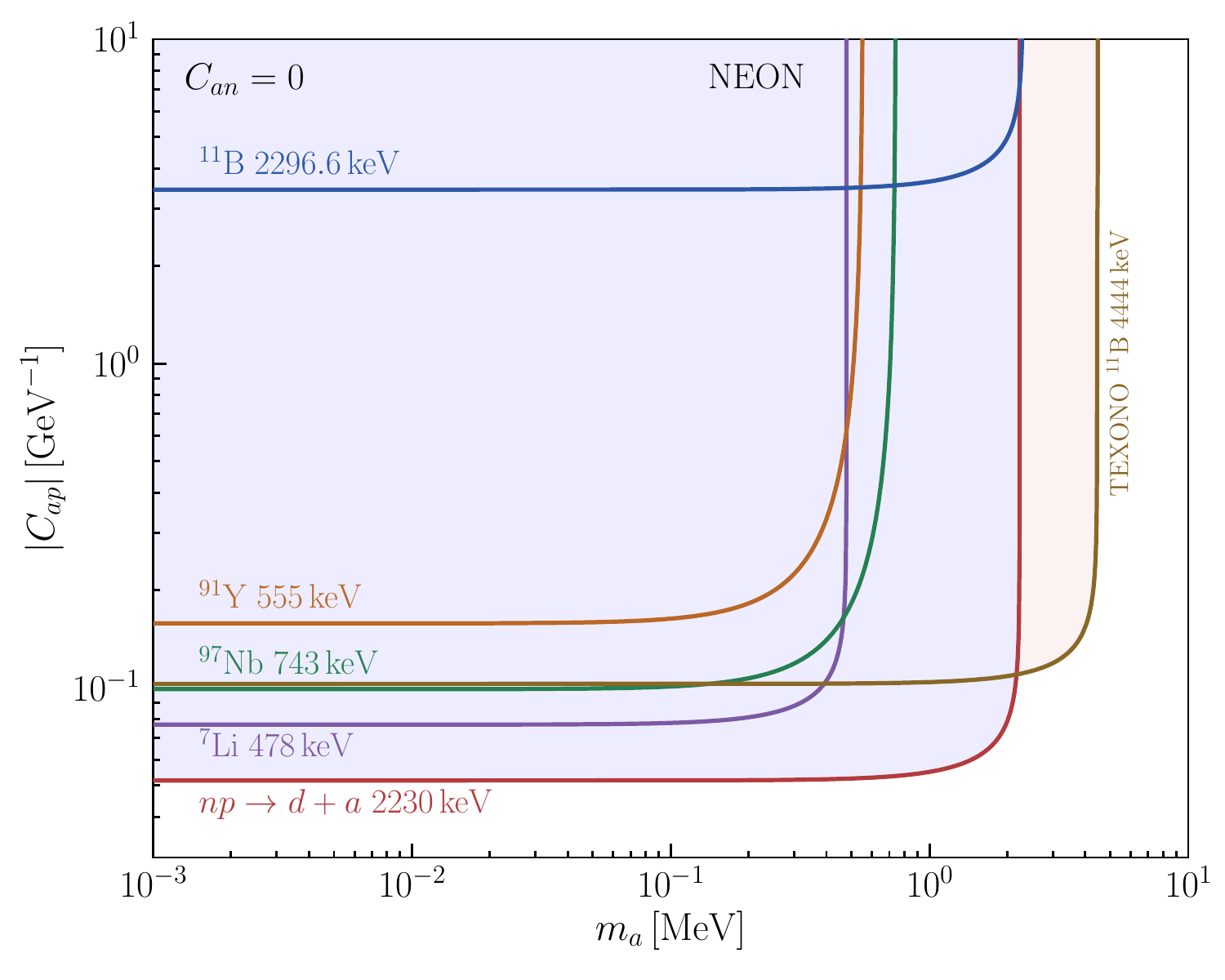}
    \includegraphics[width=0.49\linewidth]{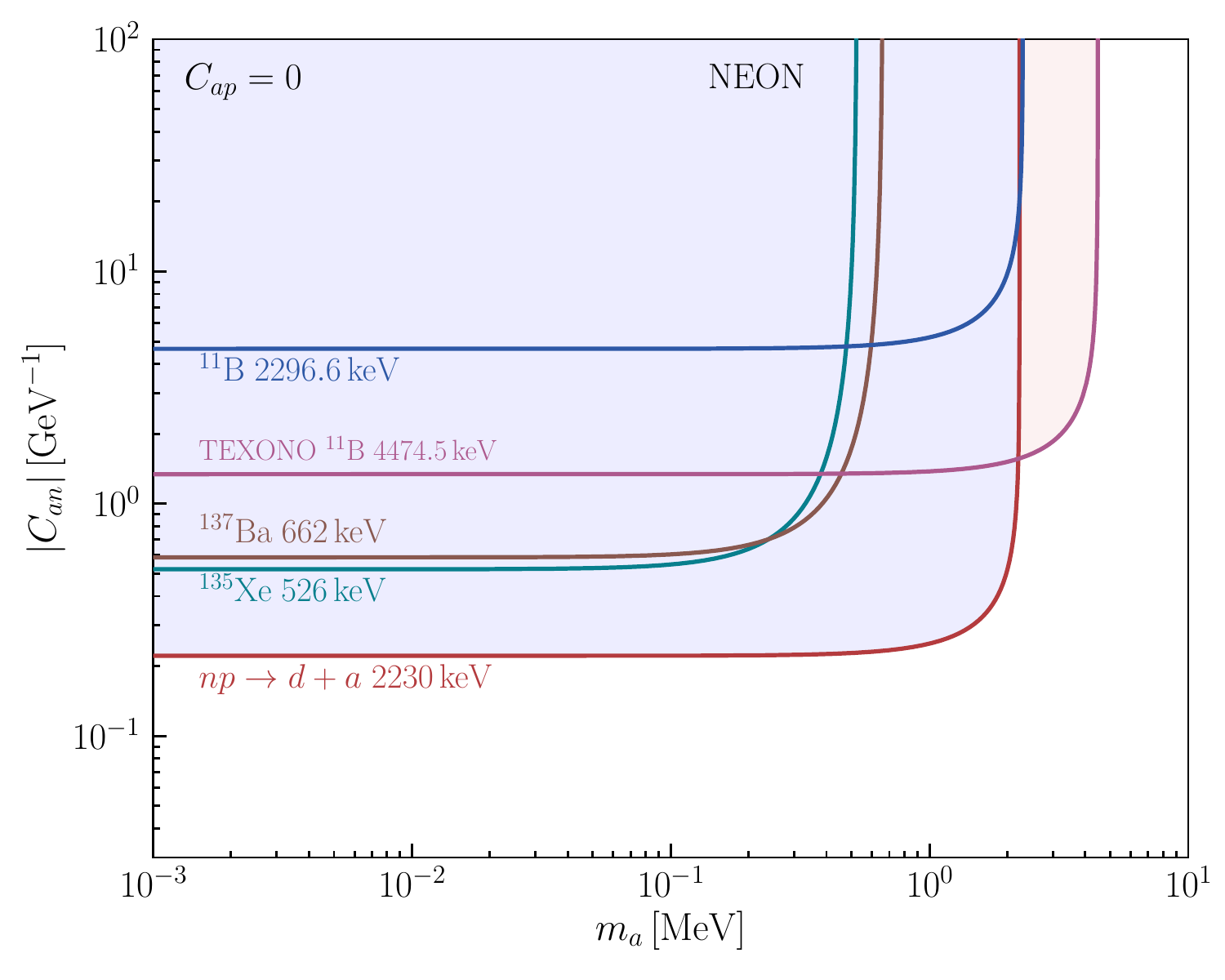}
    \caption{90\% C.L. constraints on the axion-nucleon couplings from individual transition lines for the NEON and TEXONO experiments. All lines are constraints using NEON except for the $^{11}$B 4444~keV and 4474.5~keV lines. \textit{Left: } Constraints on pure proton-coupling $C_{ap}$.
    \textit{Right:} Constraints on pure neutron-coupling $C_{an}$. }
    \label{fig:NEON_individual_line}
\end{figure}

\begin{figure}[t]
    \centering
    \includegraphics[width=0.49\linewidth]{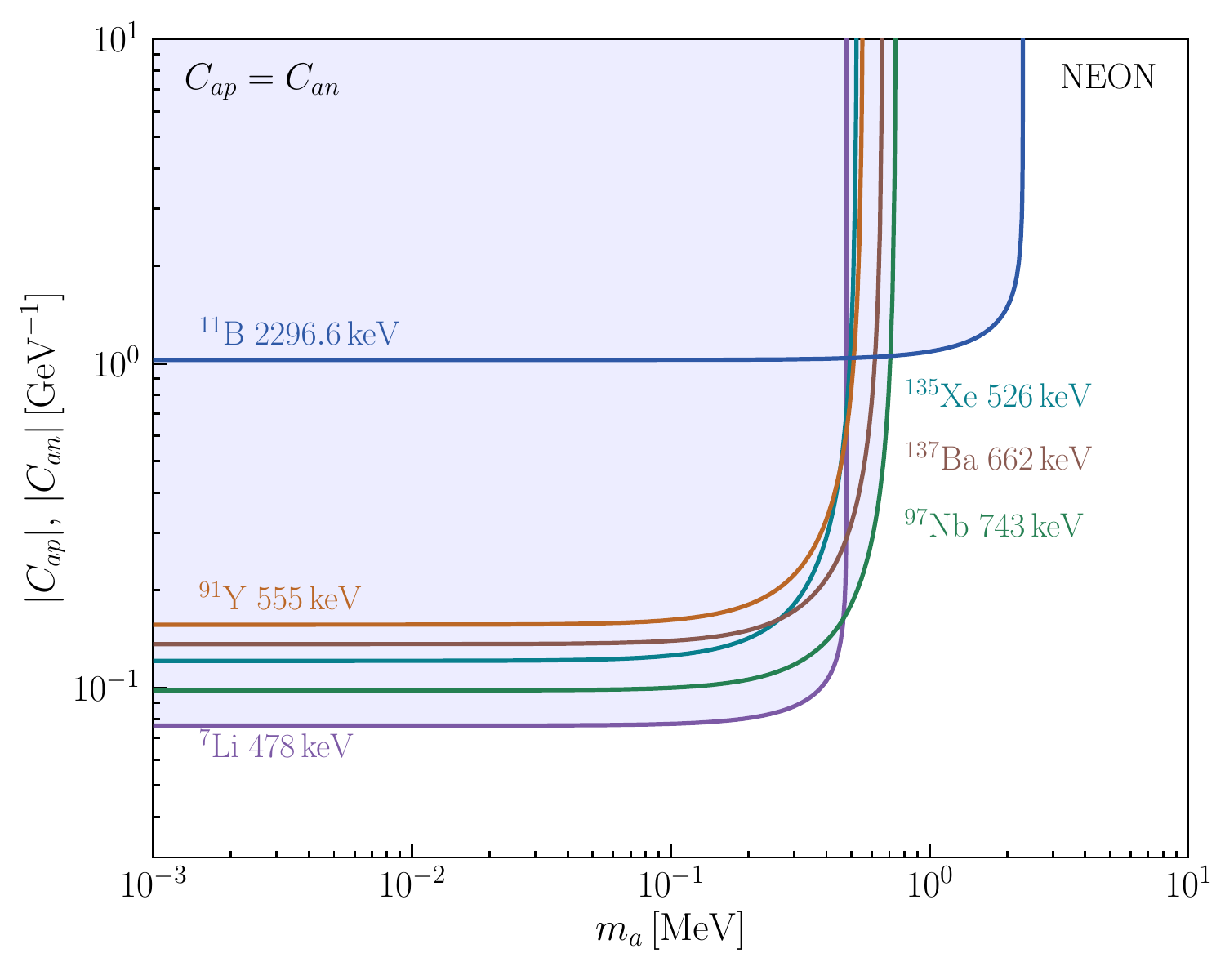}
    \includegraphics[width=0.49\linewidth]{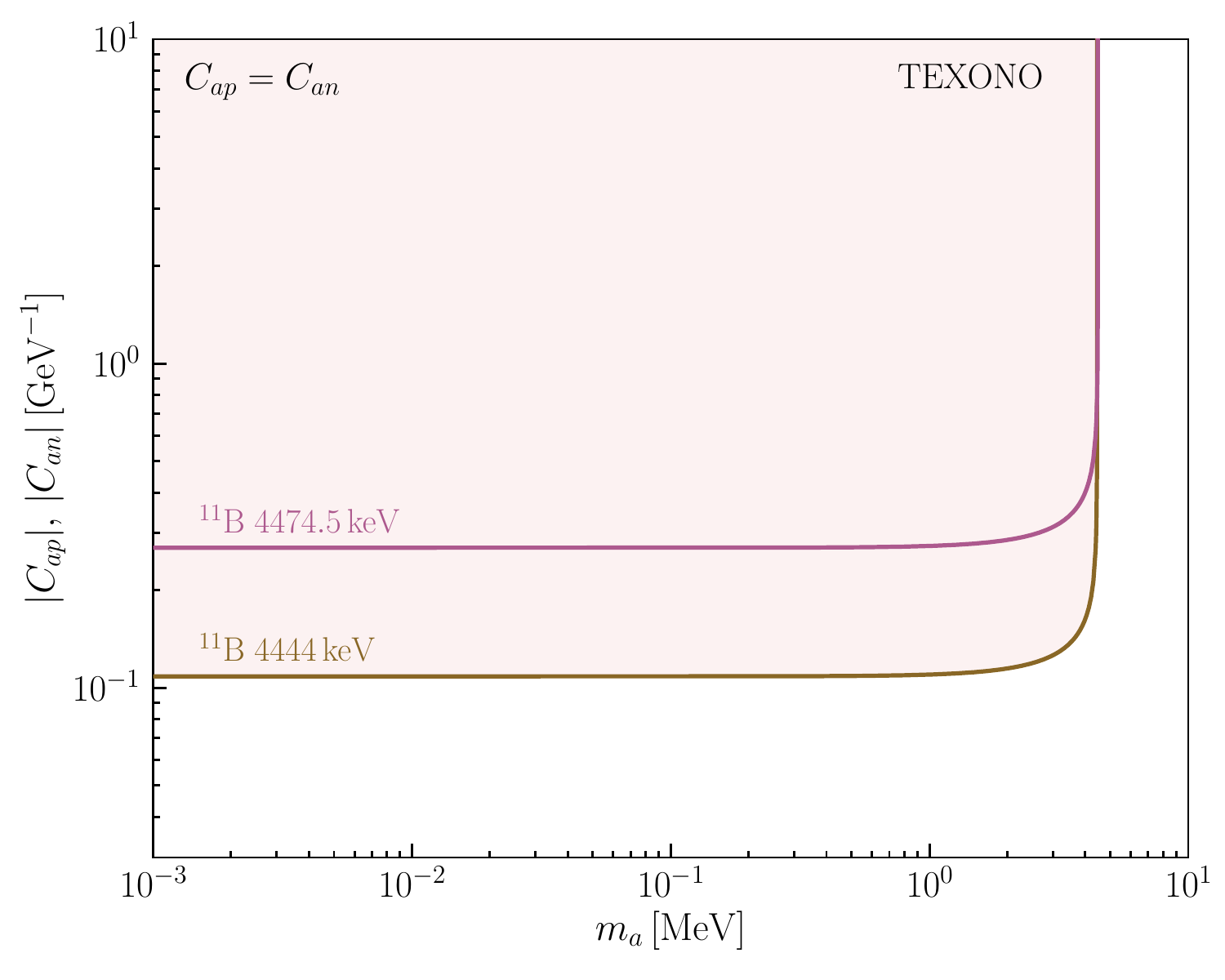}
    \caption{90\% C.L. constraints on pure isoscalar coupling $C_{ap}=C_{an}$ from NEON (left) and TEXONO (right).}
    \label{fig:NEON_TEXONO_equal_coupling}
\end{figure}

Fig.~\ref{fig:NEON_individual_line} shows the limits from individual
transitions for pure proton and pure neutron couplings. In both
cases, the $2230~\mathrm{keV}$ neutron-capture line, $n+p\to d+a$, gives
the strongest limits at low axion masses.
Fig.~\ref{fig:NEON_TEXONO_equal_coupling} shows the NEON and TEXONO limits for the isoscalar choice $C_{ap}=C_{an}$, for which the isovector amplitude for neutron capture vanishes. In NEON, the
$^{7}\mathrm{Li}^*$ line at $478~\mathrm{keV}$ gives the strongest limit
at low masses, while the $^{97}\mathrm{Nb}^{*}$ line at $743~\mathrm{keV}$
and the $^{11}\mathrm{B}^{*}$ line at $2296.6~\mathrm{keV}$ dominate at
intermediate and high masses, respectively. In TEXONO, the larger axion
flux from the $4444~\mathrm{keV}$ $^{11}\mathrm{B}^{*}$ transition yields
a substantially stronger limit than the $4474.5~\mathrm{keV}$ transition.


We also employ RECODE, RELICS and SoLid experiments to make projections on axion-nucleon couplings. RECODE proposes germanium detectors at 11 and 22 m from a 3.4 GW reactor at the Sanmen Nuclear Power Plant~\cite{Yang:2024RECODE}. We assume that the detector consists of natural germanium, with a $^{73}\mathrm{Ge}$ isotopic abundance of $7.76\%$. We adopt two benchmark scenarios to estimate the sensitivity, an exposure of $10~\mathrm{kg\cdot yr}$ with a background of $2~\mathrm{keV^{-1}kg^{-1}day^{-1}}$ (dru) in its first run and an exposure of $100~\mathrm{kg\cdot yr}$ with 0.2 dru background for future upgrade~\cite{Dai:2025kai}. RELICS is a liquid-xenon detector proposed at the same Sanmen Nuclear Power Plant, approximately 22 m from the reactor core~\cite{Cai:2024RELICS,Xie:2026RELICSPrototype}. We use a projected exposure of 20 kg$\cdot$yr and the Geant4-based electronic recoil background from the collaboration~\cite{Wang:2025RELICS}, which gives approximately 0.01 dru. The SoLid detector operated 6.3-8.9 m from the BR2 reactor, with a mean reactor power of 55 MW~\cite{SoLid:2024fgw}. 

For the projected sensitivities of RECODE, RELICS and SoLid, we approximate the detector response by a Gaussian smearing instead of \texttt{Geant4} simulations. The corresponding bin probability is

\begin{equation}
    r_{ji}=\int^{E^+_j}_{E^-_j}\frac{1}{\sqrt{2\pi w(E_i)^2}}\exp\left(-\frac{(E_{\rm rec}-E_i)^2}{2w(E_i)^2}\right)dE_{\rm rec}\,,
\end{equation}
where $w(E)$ is the detector's energy resolution.
For RECODE, we adopt the resolution parameterization as $w(E)=(35.8+16.6\sqrt{E/\rm keV})~\rm eV$~\cite{Dai:2025kai}, which gives 0.82 and 1.15 keV at 2230 and 4474.5(4445) keV, respectively. We therefore use 1 keV reconstructed energy bin width. For RELICS, we use the XENON1T measurement of $w=17.9$ keV at $E=2204.4$ keV as a resolution benchmark and use 20~keV as the reconstructed energy bin width~\cite{XENON:2020iwh}. For SoLid, we use the PVT energy resolution of approximately 12\% at 1 MeV to normalize the Gaussian response. Assuming that the resolution is square root dependent, we approximate the SoLid energy resolution as $w(E)=0.12~\mathrm{MeV}\sqrt{E/\rm MeV}$~\cite{SoLid:2020cen}.

For RECODE and RELICS, we estimate the projected sensitivity using the
quoted differential background rate $B_j$ in each reconstructed-energy
bin $j$. For the assumed exposure $\mathcal{E}_{\rm on}$ and bin width
$\Delta E_j$, the expected background and signal counts are
$N_j=B_j\mathcal{E}_{\rm on}\Delta E_j$ and
$S_j=s_j(C_{aN},m_a)\mathcal{E}_{\rm on}\Delta E_j$, respectively.
Approximating the background fluctuations as independent Gaussian
counting uncertainties with variance $N_j$, we use the test statistics
\begin{equation}
    \Delta\chi^2(C_{aN},m_a)
    = \sum_j \frac{S_j^2(C_{aN},m_a)}{2N_j}\,,
\end{equation}
where the factor of 2 in the denominator taking into account the background fluctuations when the reactor is both on and off assuming $1:1$ reactor on-off ratio.

For resonant absorption in SoLid of $478~\mathrm{keV}$ axions from
$^{7}\mathrm{Li}^{*}$ deexcitation, the emitted photon falls below the
published analysis window. We therefore use the measured rate in the
lowest energy bin of the SoLid neutrino spectrum as the background
estimate for this projection~\cite{SoLid:2024fgw}. We also consider a
hypothetical SoLid configuration with a $10~\mathrm{kg}$ boron target for
resonant absorption of axions from $^{11}\mathrm{B}^{*}$ deexcitation.
For the 4444~keV boron line, we take the background from the measured spectrum
in the bins containing the emitted photon energy after smearing.

\section{Deuteron dissociation and axion constraints from the Bugey experiment}
\label{sec:bugey}

The Bugey-5 experiment measured reactor antineutrino disintegration of
deuterons in a $267.0\pm2.0$ kg heavy-water target at a baseline of
$18.5\pm0.1$ m~\cite{Riley1999Bugey}. The experiment detected thermalized neutrons in $^{3}\mathrm{He}$
proportional counters via the exothermic reaction
$n+{}^{3}\mathrm{He}\to p+{}^{3}\mathrm{H}$ without kinetic energy threshold, which releases $764$~keV.
Events were classified by the number of neutron-capture pulses recorded
within the coincidence window. Axion-induced dissociation, $a+d\to n+p$, produces a
single neutron, as does neutral-current (NC) antineutrino disintegration,
$\bar\nu_e+d\to\bar\nu_e+n+p$. Charged-current disintegration,
$\bar\nu_e+d\to e^++n+n$, contributes to the one-neutron sample when
only one neutron is detected.

The reported NC-like disintegration rate
$R_{\rm obs}=88.1\pm11.1_{\rm stat}\pm1.2_{\rm syst}$ events per day
(Table~8 of Ref.~\cite{Riley1999Bugey}), after applying efficiency, charged-current and power corrections. We interpret this rate as the sum
of the neutrino NC rate and the axion signal. The Standard Model NC prediction is $R_{\rm NC}^{\rm SM}=87.2\pm4.4$
events per day~\cite{Riley1999Bugey}. We use a Gaussian likelihood for
the difference between the measured and predicted rates, 
% treating the
% quoted experimental and theory uncertainties as independent. For an
% extra axion-induced rate $S_a\geq0$, 
and the resulting statistic is
\begin{equation}
 \Delta\chi^2(S_a)=\frac{(S_a-\widehat S_a)^2}{u_S^2},
 \qquad
 \widehat S_a=0.9~\mathrm{day}^{-1},\qquad
 u_S=\sqrt{11.1^2+1.2^2+4.4^2}~\mathrm{day}^{-1}.
 \label{eq:bugey-likelihood}
\end{equation}
The upper crossing at $\Delta\chi^2=2.71$ gives
$S_a<20.66~\mathrm{day}^{-1}$.
For the axion signal, we sum over the four $^{11}$B transitions in
Table~\ref{tab:reactor_transition}; the thermal $np\to d+a$ line lies below the deuteron breakup
threshold after accounting for recoil. The Bugey-5 fission rate
is $7.177\times10^{24}$ per day~\cite{Riley1999Bugey}. With $N_D=1.605\times10^{28}$
target deuterons, the predicted breakup rate in events per day is
\begin{equation}
 S_a=\frac{N_D R_f}{4\pi L_{\rm det}^2}\sum_i Y_\gamma^i
 \left(\frac{\Gamma_a}{\Gamma_\gamma}\right)_i
 \sigma_{ad}(E_{a,i},C_{aN},m_a)\,.
 \label{eq:bugey-rate}
\end{equation}

To derive the axion-dissociation cross section $\sigma_{ad}$, we start from
the spatial one-body axial current in Eq.~\eqref{eq:aNN-lagrangian},
$-\nabla a\cdot(C_{ap}\boldsymbol{\sigma}_p + C_{an}\boldsymbol{\sigma}_n)$,
evaluated at the proton and neutron positions
$\mathbf{r}_{p,n}=\mathbf{R}_{\rm cm}\pm\mathbf{r}/2$, where $\mathbf{k}$ is
the incident axion momentum and $\mathbf{r}=\mathbf{r}_p-\mathbf{r}_n$ is the
relative coordinate. Factoring out the center-of-mass phase
$e^{i\mathbf{k}\cdot\mathbf{R}_{\rm cm}}$, the incident axion normalization,
and an overall phase factor $-i$, the transition operator is
\begin{equation}
    \mathcal O_a^{\rm full}
    = \mathbf{k}\cdot\left(
      C_{ap}\boldsymbol{\sigma}_p e^{i\mathbf{k}\cdot\mathbf{r}/2}
      + C_{an}\boldsymbol{\sigma}_n e^{-i\mathbf{k}\cdot\mathbf{r}/2}
    \right),
    \label{eq:bugey-full-operator}
\end{equation}
which decomposes into a spin-symmetric total-spin operator
$\boldsymbol{\sigma}_p+\boldsymbol{\sigma}_n = 2\mathbf{S}$ (conserving
total spin $\Delta S = 0$) and a spin-antisymmetric operator
$\boldsymbol{\sigma}_p-\boldsymbol{\sigma}_n$ (inducing spin flips
$\Delta S = \pm 1$), each paired with even-parity $\cos(\mathbf{k}\cdot\mathbf{r}/2)$
and odd-parity $i\sin(\mathbf{k}\cdot\mathbf{r}/2)$ spatial factors.

The initial deuteron bound state ($J_i^{\pi_i}=1^+$, $S_i=1$, $I_i=0$)
comprises coupled $^3S_1$ and $^3D_1$ components. In the
long-wavelength regime ($kr/2 \lesssim 0.1$ for $E_a \le 8.92$~MeV), breakup
is dominated by the leading even-parity spin-flip ($S_i=1 \to S_f=0$)
operator
\begin{equation}
    \mathcal O_a=\frac{C_{ap}-C_{an}}{2}\,
    \mathbf{k}\cdot(\boldsymbol{\sigma}_p-\boldsymbol{\sigma}_n)
    \cos(\mathbf{k}\cdot\mathbf{r}/2)\,,
    \label{eq:bugey-breakup-operator}
\end{equation}
where $\boldsymbol{\sigma}_p+\boldsymbol{\sigma}_n$ has vanishing matrix
elements between triplet and singlet states. Transitions to spin-triplet ($S_f=1$) continuum states are suppressed because
the leading monopole ($j_0(kr/2)$) piece of
$\mathbf{k}\cdot(\boldsymbol{\sigma}_p+\boldsymbol{\sigma}_n)$ acts only
within the bound-state multiplet (orthogonal to scattering states), while
odd-parity transitions induced by $\sin(\mathbf{k}\cdot\mathbf{r}/2)$ enter
at $\mathcal{O}(kr)$ without the low-energy $^1S_0$ virtual-state enhancement.
Within the even-parity spin-singlet ($S_f=0$, $J_f=\ell$) sector, $^1S_0$
($\ell=0$) and $^1D_2$ ($\ell=2$) are populated at leading order ($j_0(kr/2)$) from the deuteron
$^3S_1$ and $^3D_1$ components, whereas higher partial waves ($\ell \ge 4$,
such as $^1G_4$) require higher-order spherical Bessel multipoles
($j_2, j_4, \dots$) in the expansion of $\cos(\mathbf{k}\cdot\mathbf{r}/2)$
and are suppressed by at least $\mathcal{O}((kr)^4)$ in $\sigma_{ad}$. We therefore keep only the isovector contribution and leave the isoscalar contribution to the deuteron dissociation cross section for future work.

We solve the radial Schr\"odinger equation with the Argonne $v_{18}$
interaction~\cite{Wiringa1995AV18}. This potential is fitted to the deuteron
binding energy and reproduces the low-energy $np$ phase shifts, including
those in the dominant ${}^1S_0$ breakup channel. The coupled $^3S_1$ and $^3D_1$
deuteron components $u(r)$ and $w(r)$ satisfy
$\int_0^\infty dr\,(u^2+w^2)=1$. Let $p_{\rm rel}$ denote the magnitude
of the relative momentum in the outgoing $np$ center-of-mass frame.
For the $^1S_0$ and $^1D_2$ continuum states, the regular
radial solutions $v_{p_{\rm rel},\ell}(r)$ have unit asymptotic amplitude,
$v_{p_{\rm rel},\ell}(r)\to
\sin(p_{\rm rel}r-\ell\pi/2+\delta_\ell)$, where $\delta_\ell$ is the
$np$ phase shift. Taking $\mathbf{k}$ along the spin quantization axis,
$\mathbf{k}\cdot(\boldsymbol{\sigma}_p-\boldsymbol{\sigma}_n) =
k(\sigma_{p,z}-\sigma_{n,z})$ changes the spin projection from $M$ to
$M_{S_f}=0$ without altering the orbital magnetic quantum number, so the
final state has $M_{J_f}=M$. Writing $J_\ell=j_\ell(kr/2)$ for the spherical
Bessel factors, the radial overlaps are
\begin{align}
    I_S &= \int_0^\infty dr\,v_{p_{\rm rel},0}
        \bigl[uJ_0+\sqrt{2}\,wJ_2\bigr], \notag\\
    I_{D0} &= \int_0^\infty dr\,v_{p_{\rm rel},2}
        \left[\sqrt{5}\,uJ_2+\sqrt{\frac{2}{5}}\,w
        \left(J_0-\frac{10}{7}J_2+\frac{18}{7}J_4\right)\right], \notag\\
    I_{D1} &= \int_0^\infty dr\,v_{p_{\rm rel},2}
        \sqrt{\frac{3}{10}}\,w
        \left(J_0-\frac{5}{7}J_2-\frac{12}{7}J_4\right).
    \label{eq:bugey-breakup-overlaps}
\end{align}
Here $I_S$ and $I_{D0}$ arise from the $M=0$ deuteron polarization ($J_f=0$
receives no contribution from $M=\pm 1$), while $I_{D1}$ arises from $|M|=1$.
With the continuum states $\sqrt{2/\pi}\,v_{p_{\rm rel},\ell}$ normalized to
$\delta(p_{\rm rel}-p_{\rm rel}')$, we divide the golden-rule rate by the
incident flux, use the nonrelativistic continuum density
$dp_{\rm rel}/dE_{np}=\mu/p_{\rm rel}$ for relative kinetic energy $E_{np}$,
and average over the three deuteron polarizations. This gives
\begin{equation}
    \sigma_{ad}(E_a,m_a)=|C_{ap}-C_{an}|^2
    \frac{2\mu k}{3p_{\rm rel}}
    \bigl(|I_S|^2+|I_{D0}|^2+2|I_{D1}|^2\bigr),
    \label{eq:bugey-breakup-cross-section}
\end{equation}
where $\mu=m_pm_n/(m_p+m_n)$ is the $np$ reduced mass. We use the
recoil-corrected relative momentum
$p_{\rm rel}=\sqrt{[s-(m_p+m_n)^2][s-(m_p-m_n)^2]}/(2\sqrt{s})$, with
$s=m_d^2+m_a^2+2m_dE_a$, and set the cross section to zero below the breakup
threshold. The long-wavelength, zero-range limit retaining only the $^1S_0$
channel recovers the expression in Ref.~\cite{Bhusal2021}.

\section{QCD axion benchmarks and the cosmological triangle}
\label{sec:qcd-bugey}

In the normalization of Eq.~\eqref{eq:aNN-lagrangian}, the dimensionless
nucleon coefficients $c_N$ are related to the derivative couplings by
$C_{aN}=c_N/(2f_a)$, where $f_a$ is the axion decay constant. For the
canonical QCD axion, the mass and decay constant satisfy
$m_a f_a\simeq 5.70\,\mathrm{MeV\,GeV}$~\cite{GrillidiCortona:2015jxo}. In the
KSVZ model, tree-level axion-quark couplings vanish ($c_q^0=0$), and matching
the QCD-induced axial current onto nucleons yields the central values
$(c_p,c_n)=(-0.47,-0.02)$~\cite{GrillidiCortona:2015jxo}. In the DFSZ model,
defining $x\equiv\cos^2\beta$ with ultraviolet quark coefficients
$c^0_{u,c,t}=(1-x)/3$ and $c^0_{d,s,b}=x/3$, the central nucleon coefficients
are~\cite{GrillidiCortona:2015jxo}
\begin{equation}
    c_p=-0.182-0.435x,\qquad c_n=-0.160+0.414x.
    \label{eq:qcd-dfsz-nucleons}
\end{equation}
Because both nuclear axion emission [Eq.~\eqref{eq:MJ rate}] and deuteron
dissociation [$\sigma_{ad}\propto |C_{ap}-C_{an}|^2$ in
Eq.~\eqref{eq:bugey-breakup-cross-section}] depend on the interference between
proton and neutron couplings, we retain the relative signs of $(c_p,c_n)$
throughout our recast. The yellow bands in Fig.~\ref{fig:NEON_Cap} (left)
bracket the KSVZ and $x=1$ DFSZ predictions for $|c_N|/(2f_a)$, while
Fig.~\ref{fig:NEON_Cap} (right) shows the corresponding isoscalar projection
$|c_p+c_n|/(4f_a)$.

To project the Bugey-5 bound onto the axion-photon plane, we express the
low-energy coefficient of $\frac{1}{4}aF_{\mu\nu}\widetilde F^{\mu\nu}$ in
terms of $f_a$ as
\begin{equation}
    g_{a\gamma\gamma}^{(0)}=\frac{\alpha}{2\pi f_a}
    \left(\frac{E}{N}-1.92\right),
    \label{eq:bugey-photon-matching}
\end{equation}
where $E/N$ is the ratio of electromagnetic to color anomalies and the
second term arises from low-energy QCD mixing~\cite{GrillidiCortona:2015jxo}.
We take $E/N=0$ and tree-level electron coefficient $c_e=0$ for KSVZ, and
$E/N=8/3$ with $c_e=x/3$ for DFSZ, evaluating the benchmarks $x=0.1$,
$0.5$, and $1$~\cite{AristizabalSierra:2020rom,DiLuzio:2020wdo}. To map the
exclusion across the broader $(m_a, |g_{a\gamma\gamma}^{(0)}|)$ ALP plane
while fixing the KSVZ or DFSZ coupling ratios $c_N/c_\gamma$, we vary $m_a$
and $f_a$ independently with $C_{aN}=c_N/(2f_a)$ and
$g_{a\gamma\gamma}^{(0)}$ given by Eq.~\eqref{eq:bugey-photon-matching}.

Unlike the purely hadronic analysis in the main text where
$\mathcal{P}_{\mathrm{surv}}=1$, confronting the photon-coupling plane
requires accounting for in-flight axion decays $a\to\gamma\gamma$ and
$a\to e^+e^-$ over the $L_{\rm det}=18.5$~m baseline. Each transition term in
Eq.~\eqref{eq:bugey-rate} is therefore weighted by the survival probability
\begin{equation}
    \mathcal{P}_{\mathrm{surv},i}=\exp\!\left[-\frac{L_{\rm det} m_a}{k_i}
    (\Gamma_{\gamma\gamma}+\Gamma_{e^+e^-})\right]\,,
    \label{eq:bugey-photon-survival}
\end{equation}
where $k_i=\sqrt{E_{a,i}^2-m_a^2}$ and the partial decay widths are
\begin{equation}
    \Gamma_{\gamma\gamma}=\frac{m_a^3}{64\pi}
    \left|g_{a\gamma\gamma}^{\mathrm{on}}\right|^2\,,
    \qquad
    \Gamma_{e^+e^-}=\frac{m_a}{8\pi}\left(\frac{c_e m_e}{f_a}\right)^2
    \sqrt{1-\frac{4m_e^2}{m_a^2}}\,\Theta(m_a-2m_e)\,.
    \label{eq:bugey-photon-widths}
\end{equation}
The on-shell diphoton amplitude incorporates the finite-mass electron loop,
\begin{equation}
    g_{a\gamma\gamma}^{\mathrm{on}}
    =g_{a\gamma\gamma}^{(0)}+\frac{\alpha}{2\pi f_a}\,2c_e
    B_1\!\left(\frac{4m_e^2}{m_a^2}\right),
    \label{eq:bugey-photon-form-factor}
\end{equation}
where $B_1(\tau)=1-\tau f^2(\tau)$ with $f(\tau)$ and its analytic
continuation across threshold given in Ref.~\cite{Bauer:2017ris}.

The resulting 90\% C.L. Bugey-5 recast is shown in
Fig.~\ref{fig:bugey-photon-recast} in terms of $|g_{a\gamma\gamma}^{(0)}|$.
For KSVZ ($c_e=0$), only $a\to\gamma\gamma$ contributes and the upper
exclusion boundary lies above the displayed range; for DFSZ, the onset of
$a\to e^+e^-$ above $m_a=2m_e$ rapidly depletes $\mathcal{P}_{\mathrm{surv},i}$
at small $f_a$, causing the upper exclusion contour to bend back. Imposing
the QCD axion mass relation $m_a f_a\simeq 5.70\,\mathrm{MeV\,GeV}$ excludes
$m_a\simeq 0.025$--$3.3$~MeV for KSVZ and $0.015$--$1.02$~MeV for the $x=1$
DFSZ benchmark.

Notably, the Bugey-5 recast closes the remaining ``cosmological triangle''
between beam-dump, horizontal branch (HB) star, and SN~1987A
limits~\cite{DentEtAl2020,Brdar:2020dpr}. Historically spanning
$m_a\simeq 0.3$--$0.9\,\mathrm{MeV}$ and
$|g_{a\gamma\gamma}|\simeq (1.3\text{--}9.1)\times 10^{-5}\,\mathrm{GeV}^{-1}$ (narrowed to $m_a\simeq 0.33$--$0.70\,\mathrm{MeV}$ and
$|g_{a\gamma\gamma}|\simeq (1.3\text{--}2.3)\times 10^{-5}\,\mathrm{GeV}^{-1}$
by NEON~\cite{NEON:2024kwv}), this region is excluded by Big Bang
nucleosynthesis and cosmic microwave background observations under standard
cosmological assumptions~\cite{CadamuroRedondo2012,MilleaKnoxFields2015}, but
can remain viable in nonstandard cosmologies with extra relativistic
species~\cite{MilleaKnoxFields2015,DeptaEtAl2020}. Our terrestrial bound
excludes the entire triangle for KSVZ and nearly all DFSZ benchmarks
independently of cosmology; only in the $x=\cos^2\beta\to 0$ limit, where
$c_p\simeq c_n$ suppresses $|C_{ap}-C_{an}|$ in
Eq.~\eqref{eq:bugey-breakup-cross-section}, does the lower DFSZ exclusion
edge rise to $|g_{a\gamma\gamma}^{(0)}|=2.79\times 10^{-5}\,\mathrm{GeV}^{-1}$.

%%%%%%%%%%%%%%%%%%%%%%%%%%%%%%%%%%%%%%%%%%%%%%%%%%%%%%%%
\end{document}